\RequirePackage{fix-cm}
\documentclass[12pt]{article}

\usepackage[letterpaper,margin=1in]{geometry}
\usepackage{setspace}
\usepackage{mathtools}
\usepackage{amssymb}
\usepackage{amsthm}
\usepackage{bm}
\allowdisplaybreaks[2]

\usepackage{graphicx}
\usepackage{booktabs}
\usepackage{multirow}
\usepackage{threeparttable}
\usepackage{adjustbox}
\usepackage{xcolor}
\usepackage{microtype}
\usepackage{hyperref}

\usepackage[authoryear,round,longnamesfirst]{natbib}

\newenvironment{keywords}
  {\par\noindent\textit{Some key words.}\ }
  {\par}

\title{A Spatial Hierarchical Item Response Theory for Soccer Shot Outcomes}

\author{%
  Sayan Das\thanks{Email: \texttt{d.sayan@wustl.edu}.
    ORCID: 0009-0003-5558-9617.}
  \and
  Debashis Mondal\thanks{Corresponding author.
    Email: \texttt{mondal@wustl.edu}.
    ORCID: 0000-0002-3444-4852.}
}

\date{}

\begin{document}

\maketitle

\begin{center}
  \small
  Department of Statistics and Data Science\\
  Washington University in St. Louis, St. Louis, MO 63130, USA
\end{center}

\begin{abstract}
We develop a stochastic framework for soccer shot outcomes that separates opportunity generation from the outcomes observed after a shot is taken. A realized shot proceeds through three conditional stages: avoiding a defensive block, reaching the target, and converting an on-target shot into a goal. The terminal goal probability is therefore the product of three stage-specific probabilities. We model these stages using hierarchical spatial item response models in which shots are stochastically generated items and outcomes reflect structured group responses involving shooters, attacking teams, defending teams, and defensive organization. Different latent abilities and contextual variables may act at different stages, while separate spatial random fields describe variation in block survival, targeting, and final conversion. Applied to eleven seasons of English Premier League shot data, the framework provides stage-specific estimates of player, team, formation, home, game-state, shot-condition, and spatial effects, giving a detailed account of how these components combine to determine goal success.
\end{abstract}



\maketitle

\section{Introduction}
\label{sec:1}

A goal is the end of a sequence of distinct events. A scoring
opportunity must arise, and a shot must be taken. The shot must then
avoid a defensive block, reach the target, and finally beat the
goalkeeper. These stages need not depend on the same skills or
contextual variables. Team organization and defensive formation may be
especially important for creating or closing shooting lanes. Player
execution may be more important for placing an unblocked shot on
target. Finishing and goal-prevention abilities become most relevant at
the final stage. Combining blocked, missed, and saved shots into a
single ``no-goal'' outcome can therefore hide important structure.

This paper develops a statistical framework for separating these
stages and applies it to eleven seasons of English Premier League
(EPL) shot data. Shots are not fixed in advance or assigned according
to an experimental design. Their times, locations, and contexts arise
from the evolving match. We therefore regard shot times as stopping
times of an underlying stochastic process. The law governing the
generation of opportunities and shots is left unspecified. Under the
conditional structure developed in Section~\ref{sec:2}, inference on
the outcomes following a realized shot can proceed without modeling
this opportunity-generation law.

For the \(i\)th realized shot, let \(B_i=1\) indicate that the shot is
blocked. Conditional on \(B_i=0\), let \(T_i=1\) indicate that the shot
reaches the target. Conditional on \(B_i=0\) and \(T_i=1\), let
\(G_i=1\) indicate that the shot results in a goal. Thus the four
observed outcomes--blocked, missed, saved, and goal--can be represented
as
\[
\text{opportunity}
\;\longrightarrow\;
\text{shot}
\;\longrightarrow\;
\text{survives defensive block}
\;\longrightarrow\;
\text{reaches target}
\;\longrightarrow\;
\text{beats goalkeeper}.
\]
If \(Y_i\) denotes the terminal goal indicator and \(X_i\) the recorded
context of the shot, then the chain rule gives
\[
\Pr(Y_i=1\mid X_i)
=
\Pr(B_i=0\mid X_i)\,
\Pr(T_i=1\mid B_i=0,X_i)\,
\Pr(G_i=1\mid T_i=1,B_i=0,X_i).
\]
This identity requires no additional independence assumption. It
separates three different forms of success: getting the shot through
the defensive screen, placing an unblocked shot on target, and
converting an on-target shot into a goal. This sequential decomposition
is related to continuation-ratio models for ordered categorical responses
\citep{fienberg1980,agresti2010}. In the present setting, however, each stage has its own player, team, contextual, and spatial effects.

This decomposition also gives different roles to persistent latent
skills. We distinguish opportunity-related components
\(\zeta^{(1)}\) from execution- and conversion-related components
\(\zeta^{(2)}\). The first observable stage can depend on both. A clear
shooting lane reflects opportunity quality and team organization, while
individual execution may also affect whether a player can release a
shot through defensive traffic. Once the shot survives the defensive
screen, the targeting and final-conversion stages depend only on
execution- and conversion-related effects. The components in
\(\zeta^{(1)}\) do not parameterize the full process generating
opportunities; they represent persistent opportunity-related effects
that remain reflected in the first observed stage.

The three stages therefore give the effects more specific meanings.
Defensive formation has its clearest role in the probability that a
shot avoids a block. Player effects in the targeting stage describe
adjusted shot-placement or accuracy effects. Player effects in the
final stage describe adjusted finishing effects among shots that have
already reached the target. Defending-team effects can likewise have
different meanings in the blocking and final-conversion stages. The
same broad predictor structure is used at all three stages, but its
coefficients are stage-specific, allowing the importance and
interpretation of each factor to change along the pathway.

We formulate these conditional models using spatial hierarchical item
response theory. In standard item response theory, an item is given to
a respondent and the probability of success depends on respondent
ability and item difficulty; see, for example, \citet{bock2021}.
Related latent-ability models have also been used in sports
\citep{miller2014,koopman2015,albert2017,che2024}; see also
\cite{terner2021,kovalchik2023}. The present setting differs in three
ways. First, the items are generated by the match process: a shot and
its context are not fixed in advance. Second, the outcome reflects
several agents, including the shooter, attacking team, defending team,
and defensive organization, rather than a single respondent. Third, a
realized shot produces a sequence of conditional binary responses,
\[
B_i,\qquad
T_i\mid B_i=0,\qquad
G_i\mid(B_i=0,T_i=1),
\]
and different latent skills can act at different stages. The resulting model may therefore be viewed as a spatial, multistage item
response model with stochastically generated items and structured group
responses. The main statistical contribution is a multistage IRT formulation in which
a realized shot passes through successive stages and different latent
abilities can act at different stages. This separates opportunity generation
from post-shot inference and allows player, team, formation, and spatial
effects to be studied at the stage where they arise.

Spatial location also has a different meaning at each stage. Some
locations provide clearer shooting lanes. Some make it easier to place
an unblocked shot on target. Others make an on-target shot easier or
harder to convert. We therefore introduce three spatial random fields,
\[
\psi^B,\qquad
\psi^T,\qquad
\psi^G.
\]
The fields share the geometry of the soccer field but are otherwise
distinct. Shots are first oriented to a common attacking direction.
Left--right reflection and shot foot then provide a natural relation
between mirrored locations. Each surface is modeled using a
lattice-based intrinsic Gaussian autoregression.

Expected-goals models are widely used to estimate the probability that
a shot results in a goal
\citep{lucey2015,understat2019,robberechts2020,rahimian2024,
scholtes2024}. They provide an important benchmark for terminal goal
prediction. Our aim is different: we study how this probability is built
from block avoidance, targeting, and final conversion, and how player,
team, formation, contextual, and spatial effects enter these stages. Two
shots can have similar overall goal probabilities but very different
stage-specific probabilities. The intermediate outcomes allow these
differences to be studied directly.

The framework is applied to eleven EPL seasons and all participating
teams. The size of the dataset allows simultaneous estimation of player,
attacking- and defending-team, formation, home, game-state, season,
interaction, and spatial effects. The hierarchical structure provides
partial pooling across players, teams, formations, and other factors. The three-stage decomposition gives these effects interpretations that cannot be obtained from a single goal-versus-no-goal analysis.

\begin{figure}
\centering
\includegraphics[width=0.9\textwidth]{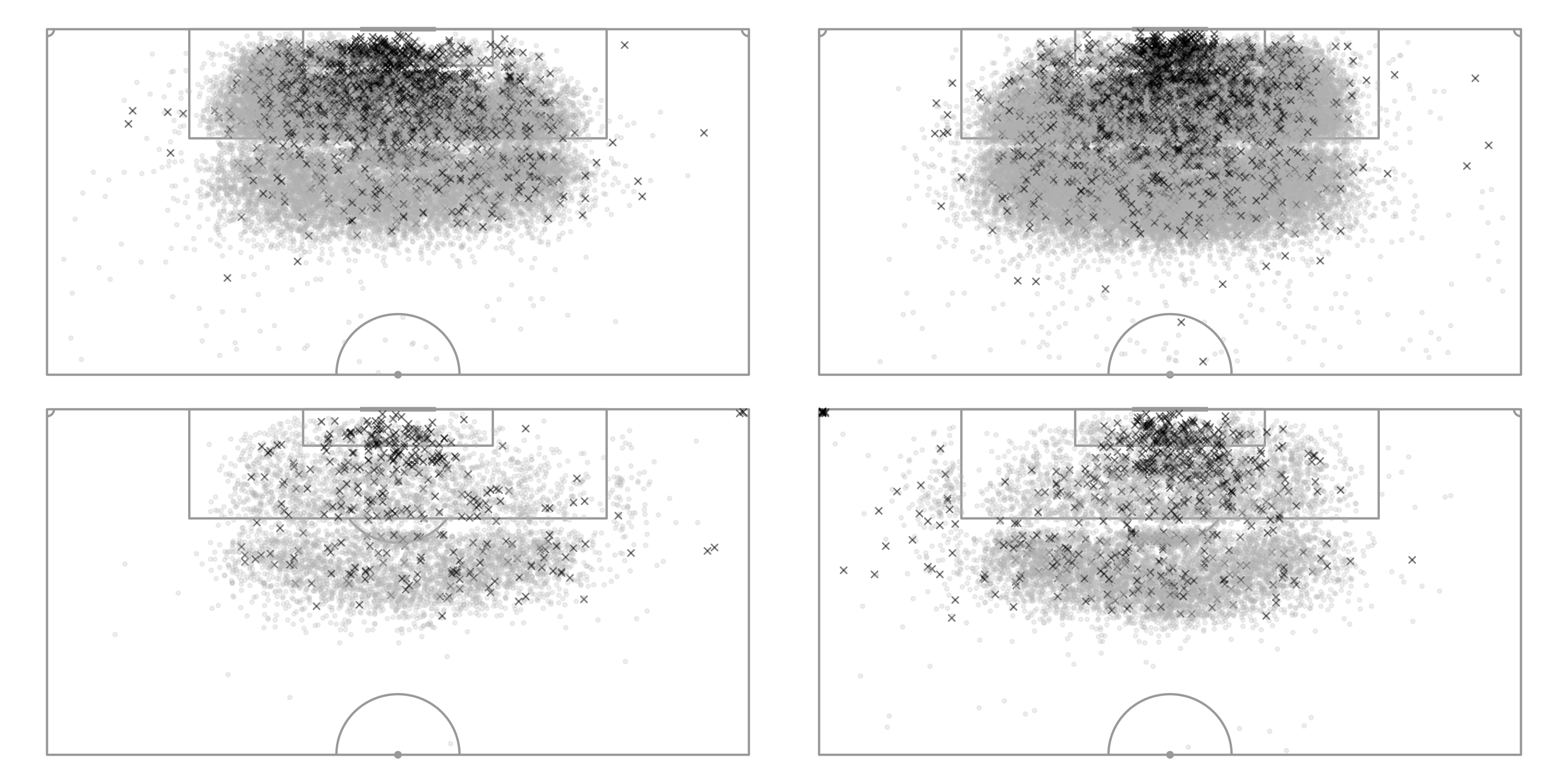}
\caption{Shot locations by shot foot and match situation. Starting from
the upper left and moving clockwise: left-footed shots from open play,
right-footed shots from open play, right-footed shots from set pieces,
and left-footed shots from set pieces. The shot locations show strong
spatial variation and approximate reflectional structure.}
\label{fig:bashot}
\end{figure}

Figure~\ref{fig:bashot} illustrates the spatial structure in the shot
data, separated by shot foot and match situation. The field geometry and
the approximate reflectional patterns motivate the spatial constraints
used below.

The rest of the paper is organized as follows.
Section~\ref{sec:2} develops the stochastic formulation and sequential
decomposition of shot outcomes. Section~\ref{sec:4} develops the three
spatial hierarchical IRT models, including their stage-specific effects
and posterior computation. Section~\ref{sec:5} presents the EPL analysis,
and Section~\ref{sec:6} gives the predictive comparisons. The paper
concludes with a discussion and extensions to richer freeze-frame and
tracking data.

\section{Stochastic models of opportunities and shot success}
\label{sec:2}

Let \(\Omega\) denote the spatial domain of the soccer field, discretized
into unit squares, and let \(t=1,2,\ldots\) denote discrete time steps,
such as seconds or freeze frames. Let \(F_t\) denote the full state of
the match at time \(t\). In principle, \(F_t\) may contain player and
ball locations, possession, scoreline, tactical configuration, and other
time-varying information.

For each \(x\in\Omega\), let \(d(x,t)\in\{0,1\}\) indicate whether a
shot is taken from location \(x\) at time \(t\). We leave the stochastic
law governing the evolution of the match and the generation of shots
unspecified. Write this law generically as
\[
q\{F_t,d(\cdot,t)\mid\mathcal F_{t-1}\},
\]
where \(\{\mathcal F_t\}\) is the natural history of the match. Our
interest is not in modeling when or where shots are generated, but in
the outcomes that follow once a shot has occurred.

For convenience, suppose that the state process admits a Markov
representation. Let
\[
\tau_1<\tau_2<\cdots<\tau_K
\]
denote the successive shot times, where
\[
\tau_i
=
\inf\left\{
t>\tau_{i-1}:
\sum_{x\in\Omega}d(x,t)=1
\right\}.
\]
These are stopping times with respect to \(\{\mathcal F_t\}\). Let
\(x_i\) denote the location of the \(i\)th shot. We write
\[
X_i=H(F_{\tau_i},x_i)
\]
for the recorded context of that shot, where \(H\) selects the variables
available for analysis. Thus \(F_{\tau_i}\) is the full match state,
whereas \(X_i\) contains the information observed in the data. The
Markov construction is used only to formalize the stochastic generation
of shots; the statistical model below is stated in terms of the
conditional distributions at the realized shot times.

We distinguish two collections of persistent latent effects,
\[
\zeta=\{\zeta^{(1)},\zeta^{(2)}\},
\qquad
\zeta^{(2)}
=
\left(
\zeta_B^{(2)},
\zeta_T^{(2)},
\zeta_G^{(2)}
\right).
\]
The components of \(\zeta^{(1)}\) describe opportunity-quality effects
that remain visible after a shot has been taken. Examples include
persistent attacking-team ability to create a clear shooting lane and
defending-team ability to close such lanes or block attempts. These
effects do not parameterize the full opportunity-generation law \(q\).

The components of \(\zeta^{(2)}\) describe execution- and
conversion-related effects at the three successive stages.
Specifically, \(\zeta_B^{(2)}\) contains execution-related effects
associated with avoiding a defensive block, \(\zeta_T^{(2)}\) contains
effects associated with placing an unblocked shot on target, and
\(\zeta_G^{(2)}\) contains effects associated with final conversion
among on-target shots. These may include stage-specific player,
attacking-team, defending-team, and goalkeeper-related effects, as
appropriate.

\subsection{Sequential outcomes following a realized shot} \label{sec:21}

A realized shot has one of four observed outcomes: blocked, missed,
saved, or goal. We represent these outcomes through the sequence
\[
\text{opportunity}
\;\longrightarrow\;
\text{shot}
\;\longrightarrow\;
\text{survives defensive block}
\;\longrightarrow\;
\text{reaches target}
\;\longrightarrow\;
\text{goal}.
\]

For the \(i\)th shot, let 
\[
B_i=
\begin{cases}
1, & \text{if the shot is blocked},\\
0, & \text{otherwise}.
\end{cases}
\]
Conditional on \(B_i=0\), define
\[
T_i=
\begin{cases}
1, & \text{if the shot reaches the target, that is, is saved or results in a goal},\\
0, & \text{if the shot is missed}.
\end{cases}
\]
Shots that hit the woodwork without scoring are included among the
off-target shots. Conditional on \(B_i=0\) and \(T_i=1\), define
\[
G_i=
\begin{cases}
1, & \text{if the shot results in a goal},\\
0, & \text{if the shot is saved}.
\end{cases}
\]
Thus,
\[
\begin{array}{c|ccc}
\text{outcome} & B_i & T_i & G_i\\
\hline
\text{blocked} & 1 & - & -\\
\text{missed}  & 0 & 0 & -\\
\text{saved}   & 0 & 1 & 0\\
\text{goal}    & 0 & 1 & 1
\end{array}
\]
where a dash denotes that the response is structurally undefined because the shot did not enter the corresponding risk set.

The first stage lies between opportunity quality and shot execution. A
shot taken through a clear shooting lane is less likely to be blocked,
but individual execution, such as a quick release, can also affect this
outcome. We therefore allow both groups of latent effects to enter
\[
p_{B,i}
=
\Pr\Bigl(
B_i=0
\mid
X_i,\zeta^{(1)},\zeta^{(2)},\delta_B \Bigr)=
p_B\!\left(
X_i;
\zeta^{(1)},
\zeta_B^{(2)},
\delta_B
\right).
\]
Here \(\delta_B\) denotes the observed contextual effects used in the
blocking model.

Conditional on surviving the block, we model the probability of
reaching the target as
\[
p_{T,i}
=
\Pr\Bigl(
T_i=1
\mid
B_i=0,X_i,\zeta^{(2)},\delta_T
\Bigr)= p_T\!\left(
X_i;
\zeta_T^{(2)},
\delta_T
\right).
\]
This stage is primarily associated with shot placement and accuracy.
The player effects in this model therefore have a natural interpretation
as adjusted shot-placement effects.

Finally, among shots that reach the target, define
\[
p_{G,i}
=
\Pr\Bigl(
G_i=1
\mid
T_i=1,B_i=0,X_i,\zeta^{(2)},\delta_G
\Bigr)= p_G\!\left(
X_i;
\zeta_G^{(2)},
\delta_G
\right).
\]
This is the final conversion stage. The remaining outcome is goal versus
save, so player finishing and defending-team or goalkeeper-related
effects have their clearest interpretation here.

The latent structure can therefore be summarized as
\[
\begin{array}{c|c}
\text{stage} & \text{persistent latent effects}\\
\hline
B_i=0
&
\zeta^{(1)},\,\zeta_B^{(2)}
\\
T_i=1\mid B_i=0
&
\zeta_T^{(2)}
\\
G_i=1\mid B_i=0,T_i=1
&
\zeta_G^{(2)}.
\end{array}
\]

Let \(Y_i\) denote the terminal indicator that the \(i\)th shot results
in a goal. By the chain rule,
\begin{equation}
\label{eq:goal-product}
\Pr(Y_i=1\mid X_i)
={}
\Pr(B_i=0\mid X_i)\,
\times
\Pr(T_i=1\mid B_i=0,X_i)
\times
\Pr(G_i=1\mid B_i=0,T_i=1,X_i).
\end{equation}
This identity requires no additional independence assumption. It shows
that terminal goal success is composed of three distinct conditional
successes: avoiding a block, reaching the target, and converting an
on-target shot.

For the \(i\)th realized shot, the corresponding conditional likelihood
contribution is
\[
L_i^{\mathrm{shot}}
={}
p_{B,i}^{\,1-B_i}
(1-p_{B,i})^{B_i}\\
\times
\left\{
p_{T,i}^{\,T_i}
(1-p_{T,i})^{1-T_i}
\right\}^{1-B_i}\\
\times
\left\{
p_{G,i}^{\,G_i}
(1-p_{G,i})^{1-G_i}
\right\}^{(1-B_i)T_i}.
\]

\subsection{Separation from opportunity generation}

The shot times \(\tau_i\), locations \(x_i\), and contexts \(X_i\) are
generated by the evolving match. They therefore do not form an
externally specified or randomly sampled collection of items. The main
statistical assumption is that, after conditioning on the relevant shot
context and persistent effects, the post-shot outcomes do not depend
further on the previous match history.

For the blocking stage, we assume
\[
\Pr\bigl(
B_i=0
\mid
\mathcal F_{\tau_i^-},X_i,d(x_i,\tau_i)=1,
\zeta^{(1)},\zeta^{(2)}
\bigr)\\
=
\Pr\bigl(
B_i=0
\mid
X_i,d(x_i,\tau_i)=1,
\zeta^{(1)},\zeta^{(2)}
\bigr).
\]
For the subsequent stages, we assume
\[
\Pr\bigl(
T_i=1
\mid
\mathcal F_{\tau_i^-},X_i,B_i=0,
\zeta^{(1)},\zeta^{(2)}
\bigr)\\
=
\Pr\bigl(
T_i=1
\mid
X_i,B_i=0,\zeta^{(2)}
\bigr),
\]
and
\[
\Pr\bigl(
G_i=1
\mid
\mathcal F_{\tau_i^-},X_i,B_i=0,T_i=1,
\zeta^{(1)},\zeta^{(2)}
\bigr)\\
=
\Pr\bigl(
G_i=1
\mid
X_i,B_i=0,T_i=1,\zeta^{(2)}
\bigr).
\]
The first relation allows block survival to depend on both
opportunity-quality and execution effects. The second and third state
that, after a shot has passed the defensive screen, its placement and
final conversion do not depend directly on \(\zeta^{(1)}\).

Let
\[
\varphi=(\delta_B,\delta_T,\delta_G).
\]
The opportunity law \(q\) is left unspecified, while
\(\zeta^{(1)},\zeta^{(2)}\), and \(\varphi\) index the conditional
post-shot models. Conditional on the realized shots and their recorded
contexts, the likelihood for these parameters is therefore
\[
\mathcal L_{\mathrm{shot}}
\bigl(
\zeta^{(1)},\zeta^{(2)},\varphi
\bigr)
=
\prod_{i=1}^{K}
L_i^{\mathrm{shot}}.
\]
Thus inference for the post-shot effects can proceed without specifying
or estimating the opportunity-generation law.

Given a prior
\[
\pi\bigl(
\zeta^{(1)},\zeta^{(2)},\varphi
\bigr),
\]
the corresponding conditional posterior is
\begin{equation*}
\label{eq:posterior}
\pi\bigl(
\zeta^{(1)},\zeta^{(2)},\varphi
\mid
\mathcal D
\bigr)
\quad\propto \quad
\pi\bigl(
\zeta^{(1)},\zeta^{(2)},\varphi
\bigr)
\prod_{i=1}^{K}
L_i^{\mathrm{shot}},
\end{equation*}
where
\[
\mathcal D
=
\left\{
X_i,B_i;\
T_i\ \text{if }B_i=0;\
G_i\ \text{if }B_i=0,T_i=1:
i=1,\ldots,K
\right\}.
\]

The distinction between the full state \(F_{\tau_i}\) and the recorded
context \(X_i\) is important in the application. The data contain shot
location, formation, game state, and other recorded variables, but they
do not contain the complete positions of defenders, teammates, and the
goalkeeper at every shot. Nor do they directly measure instantaneous
defensive pressure. The conditional assumptions above should therefore
be understood relative to the recorded state used in the fitted model.
Richer freeze-frame or tracking data can enlarge \(X_i\) and weaken this
approximation without changing the basic formulation.

\section{Stage-specific spatial hierarchical IRT models}
\label{sec:4}

Section~\ref{sec:2} shows that the terminal outcome of a realized shot is determined
through three successive stages. The shot must first avoid a defensive
block, an unblocked shot must then reach the target, and an on-target shot
must finally beat the goalkeeper. Let $n$ denote the total number of
realized shots in the data. Accordingly, let
\[
\mathcal I_B=\{1,\ldots,n\},\qquad
\mathcal I_T=\{i:B_i=0\},\qquad
\mathcal I_G=\{i:B_i=0,\ T_i=1\}
\]
denote the three risk sets. Define
\[
Y_i^B=1-B_i,\qquad Y_i^T=T_i,\qquad Y_i^G=G_i.
\]
Thus, success in Model $B$ means that the shot is not blocked; success in
Model $T$ means that an unblocked shot reaches the target; and success in
Model $G$ means that an unblocked, on-target shot becomes a goal.  For
$S\in\{B,T,G\}$, following notations in Section~\ref{sec:21} we assume
\begin{equation}
Y_i^S\mid p_{S,i}\sim \operatorname{Bernoulli}(p_{S,i}),
\qquad
\operatorname{logit}(p_{S,i})=\eta_i^S,
\qquad i\in\mathcal I_S.
\label{eq:stage-response}
\end{equation}
Each model is therefore fitted only to shots that have reached its stage.  In
particular, a blocked shot is not recorded as a failure in Models $T$ and
$G$, and a missed shot is not recorded as a failure in Model $G$; the later
responses are structurally undefined for these observations.

The three models use the same hierarchical predictor structure but have
distinct, stage-specific parameters.  This allows each covariate to operate
differently at the three stages while preserving a common interpretation and
making their posterior effects directly comparable.

\subsection{A common predictor for the three stages}
\label{subsec:common-predictor}

For shot $i$, let $k_i$ and $j_i$ denote the attacking and defending teams,
respectively; $l_i$ the defending formation; $a_i$ the player's position and
$c_i$ the player nested within that position; $m_i$ the home--away indicator;
$q_i$ the shot situation; $b_i$ the match-time interval; $w_i$ the attacking
team's game-state advantage; $s_i$ the season; $h_i$ the shooting foot; and
$x_i$ the spatial cell from which the shot is taken.  For every
$S\in\{B,T,G\}$, we specify
\begin{align}
\eta_i^S={}&
 \alpha_{1,k_i}^S-\alpha_{2,j_i}^S-\kappa_{l_i}^S
 +\phi_{a_i,c_i}^S
 +\beta_{m_i}^S+\upsilon_{q_i}^S+\tau_{b_i}^S
 +\nu_{w_i}^S+\varsigma_{s_i}^S+\rho_{h_i,x_i}^S +\vartheta_{m_i,s_i}^S
 +\varrho_{1,m_i,k_i}^S-\varrho_{2,m_i,j_i}^S,
\label{eq:stage-linear-predictor}
\end{align}
where
\begin{equation*}
\phi_{a,c}^S=\gamma_a^S+\varphi_{a,c}^S.
\label{eq:player-hierarchy}
\end{equation*}
Here, $\gamma_a^S$ is the effect of playing position and
$\varphi_{a,c}^S$ is the deviation of player $c$ from the mean of position
$a$ at stage $S$.  The parameters $\beta^S$, $\upsilon^S$, $\tau^S$,
$\nu^S$, and $\varsigma^S$ represent the home, shot-situation, time-interval,
game-state, and season effects, respectively.  The interaction
$\vartheta^S$ allows the home effect to vary by season, while
$\varrho_1^S$ and $\varrho_2^S$ allow the home effect to vary across the
attacking and defending teams.  The term $\rho_{h,x}^S$ is the stage-specific
spatial effect after accounting for the foot used to take the shot.

The signs in \eqref{eq:stage-linear-predictor} follow the item-response
interpretation. Larger $\alpha_{1,k}^S$ and $\phi_{a,c}^S$ increase the
probability of success at stage $S$, whereas larger $\alpha_{2,j}^S$ and
$\kappa_l^S$ represent greater resistance from the defending team and
formation and therefore enter the predictor negatively. The substantive
meaning of these effects changes across stages. In Model $B$, they concern
whether a shot passes through the defensive screen. In Model $T$, they
concern whether an unblocked shot reaches the target. In Model $G$, they
concern final conversion among unblocked shots that reach the target. The
defending-team effect in Model $G$ therefore represents team-level final
goal prevention, which may include goalkeeping, rather than isolated
goalkeeper ability.

By \eqref{eq:goal-product}, conditional on the stage-specific parameters,
the probability that a realized shot becomes a goal is
\[
\Pr(Y_i=1\mid X_i,\text{ stage-specific parameters})
=
p_{B,i}p_{T,i}p_{G,i}.
\]
Conditional independence of the
observations is assumed within each stage after conditioning on the latent
effects and observed covariates.  We assign separate priors to the parameters
of the three stages, so their posterior analyses may be conducted separately.

\subsection{Item-response interpretation}
\label{subsec:irt-interpretation}

Each realized shot can be viewed as an item presented successively to three
response groups. At the blocking stage, the attacking team and shooter act
against the resistance of the defending team and formation. Conditional on
the shot avoiding a block, the second response records whether the shooter
places the ball on target. Conditional on reaching the target, the final
response records whether the attacking components overcome the defending
team's final line of goal prevention. The relevant abilities and
difficulties are allowed to differ across the three stages rather than being
summarized by a single goal-versus-no-goal response.

The stage-specific formulation is important because a covariate need not
operate uniformly throughout the scoring mechanism.  For example, a player
may be especially effective at avoiding blocks without being unusually
accurate after the shot is through, while a defending team may suppress goals
primarily through shot obstruction or through final goal prevention.  The
models estimate these observable stage-specific associations; without
player-tracking or freeze-frame data, they are not interpreted as direct or
causal measures of defensive pressure.

\subsection{Stage-specific spatial effects}
\label{subsec:spatial-effect}

Spatial location can affect the three stages of shot success in different ways. Some locations provide clearer shooting lanes, some make it easier to place an unblocked shot on target, and others make an on-target shot easier or harder to convert. We therefore estimate a separate spatial field for each stage.

Let $\Omega$ denote the regular lattice obtained by partitioning the attacking half of the field into a $d_{\mathrm{len}}\times d_{\mathrm{wdt}}$ grid. Let $u$ and $v$ denote the lateral and longitudinal coordinates, respectively. Because teams switch ends during a match, we first orient all shot locations toward a common goal. If $x_i=(u_i,v_i)$ is the recorded location and $\chi_i\in\{-1,1\}$ identifies the direction of attack, the oriented location is $(u_i,\widetilde v_i)$, where
\[
\widetilde v_i=\chi_i v_i.
\]
After this transformation, the opponent's goal lies in the same direction for every shot.

For each stage $S\in\{B,T,G\}$, let
\[
\boldsymbol\psi^S=(\psi_x^S:x\in\Omega)^\top
\]
denote the underlying latent spatial field, and let $h=0$ and $h=1$ indicate right- and left-footed shots, respectively. We use the approximate left--right symmetry of the field by reflecting the same latent surface according to the foot used to take the shot:
\begin{equation}
\rho_{h,u,\widetilde v}^S
=
\xi_h^S
+\psi_{u,\widetilde v}^S\mathbf 1\{h=0\}
+\psi_{-u,\widetilde v}^S\mathbf 1\{h=1\},
\qquad S\in\{B,T,G\}.
\label{eq:spatial-stage}
\end{equation}
Thus, a left-footed shot at $(u,\widetilde v)$ uses the same underlying spatial field as a right-footed shot at the reflected location $(-u,\widetilde v)$. The parameter $\xi_h^S$ allows an additional stage-specific effect of the shooting foot. This construction permits footedness to interact with the side of the field without requiring two unrelated spatial surfaces at each stage.

The three fields $\boldsymbol\psi^B$, $\boldsymbol\psi^T$, and $\boldsymbol\psi^G$ are otherwise distinct. The field $\boldsymbol\psi^B$ describes residual spatial variation in the probability that a shot avoids a block, $\boldsymbol\psi^T$ describes residual spatial variation in the probability that an unblocked shot reaches the target, and $\boldsymbol\psi^G$ describes residual spatial variation in the probability that an unblocked, on-target shot results in a goal. These fields capture spatially structured associations remaining after adjustment for the other modeled factors; they are not intended to replace instantaneous information about defender or goalkeeper locations.

For each stage, we assign an intrinsic Gaussian conditional autoregressive prior to $\boldsymbol\psi^S$; see, for example, \cite{besag1995,rue2005,besag2005,lindgren2011,dutta2015,mondal2025}. Let $\omega_{x,x'}$ denote non-negative symmetric neighborhood weights, with $\omega_{x,x'}>0$ only when $x'$ is a neighbor of $x$, and define
\[
\omega_{x+}=\sum_{x'\neq x}\omega_{x,x'}.
\]
The full conditional moments of the spatial effect at cell $x$ are
\begin{equation}
\operatorname{E}\!\left(
\psi_x^S\mid\boldsymbol\psi_{-x}^S,\lambda_\psi^S
\right)
=
\sum_{x'\neq x}
\frac{\omega_{x,x'}}{\omega_{x+}}\psi_{x'}^S,
\qquad
\operatorname{Var}\!\left(
\psi_x^S\mid\boldsymbol\psi_{-x}^S,\lambda_\psi^S
\right) =
\frac{1}{\lambda_\psi^S\omega_{x+}}.
\label{eq:icar-conditionals}
\end{equation}
In the first-order specification used here, $\omega_{x,x'}=1$ when two cells share an edge and is zero otherwise. Consequently, an interior cell has four equally weighted neighbors.

Equivalently, the intrinsic precision matrix is $\lambda_\psi^S R$, where $R$ is the graph Laplacian with entries
\[
R_{x,x}=\omega_{x+},
\qquad
R_{x,x'}=-\omega_{x,x'},
\quad x\neq x'.
\]
For a connected lattice, $\operatorname{rank}(R)=|\Omega|-1$, and the intrinsic prior has the generalized density
\begin{equation}
\pi(\boldsymbol\psi^S\mid\lambda_\psi^S)
\propto
(\lambda_\psi^S)^{r_\psi/2}
\exp\left\{
-\frac{\lambda_\psi^S}{2}
(\boldsymbol\psi^S)^\top R\boldsymbol\psi^S
\right\},
\qquad
r_\psi=\operatorname{rank}(R)=|\Omega|-1.
\label{eq:icar-prior}
\end{equation}
We use the same neighborhood matrix $R$ at all three stages because the underlying field geometry is unchanged, but allow distinct precision parameters,
\(\lambda_\psi^B,\qquad
\lambda_\psi^T,\) and
\(\lambda_\psi^G,\)
so that the magnitude and smoothness of spatial variation may differ across block avoidance, targeting, and final conversion.

The intrinsic autoregressive construction smooths neighboring cells while retaining a sparse precision matrix. Unlike a parametric distance--angle specification, it permits localized and non-monotone spatial patterns. Higher-order neighborhood structures can be accommodated in the same framework, although the analysis uses the first-order specification. Moreover, as the lattice is refined, the first-order intrinsic autoregression has a continuum connection with the de Wijs process; see \citet{matheron1971,mccullagh2002,besag2005,mondal2015}. This provides additional motivation for using the same spatial construction on relative field coordinates across stadiums whose physical dimensions may differ slightly.

We do not impose a sum-to-zero constraint on $\boldsymbol\psi^S$. Because
$R\boldsymbol 1=\boldsymbol 0$, adding a common constant to all components
of $\boldsymbol\psi^S$ leaves the intrinsic prior penalty unchanged. We
therefore omit a separate intercept from
\eqref{eq:stage-linear-predictor}. After centering the nonspatial factorial
effects, the constant component of $\boldsymbol\psi^S$ represents the
baseline log odds for stage $S$. This convention differs from the more common specification with an explicit
intercept and a centered spatial field. Although the intrinsic autoregression prior is improper,
the Bernoulli likelihood identifies the constant component in the present
data, which contain both successes and failures at every stage. The resulting
conditional posterior precision is therefore nonsingular.

\subsection{Prior distributions and identifiability}
\label{subsec:priors-identifiability}

All parameters are stage-specific, and the same prior construction is applied
independently for $S=B,T,G$.  For a generic $d$-level nonspatial factor
$\boldsymbol\theta^S=(\theta_1^S,\ldots,\theta_d^S)^\top$, we begin with
exchangeable Gaussian priors,
\begin{equation*}
\theta_r^S\mid\lambda_\theta^S
\stackrel{\mathrm{ind}}{\sim}
N\!\left(0,(\lambda_\theta^S)^{-1}\right),
\qquad r=1,\ldots,d,
\label{eq:exchangeable-prior}
\end{equation*}
and impose
\begin{equation*}
\sum_{r=1}^d\theta_r^S=0.
\label{eq:sum-zero}
\end{equation*}
This convention is applied to the attacking-team, defending-team, defending-
formation, position, home, situation, time, game-state, season, and shooting-
foot effects.  Thus every coefficient is interpreted as a deviation from the
corresponding stage-specific average rather than relative to an arbitrarily
selected reference category.  Separate constraints are imposed on the
attacking- and defending-team effects.  For the nested player hierarchy, we
use
\[
\sum_a\gamma_a^S=0,
\qquad
\sum_{c=1}^{n_a}\varphi_{a,c}^S=0
\quad\text{for every position }a,
\]
so that $\gamma_a^S$ represents the mean effect of position $a$ and
$\varphi_{a,c}^S$ represents a within-position player deviation.

For an interaction array, the sum-to-zero constraint is imposed over each
margin.  In particular,
\[
\sum_m\vartheta_{m,s}^S=0\quad\text{for every }s,
\qquad
\sum_s\vartheta_{m,s}^S=0\quad\text{for every }m,
\]
with analogous constraints for the home-by-attacking-team and
home-by-defending-team interactions.  These restrictions separate the
interaction terms from their corresponding main effects.  No such centering
restriction is imposed on the spatial field, for the reason given in
Subsection~\ref{subsec:spatial-effect}.

Computationally, the last level of a constrained $d$-level factor may be
written as the negative sum of the first $d-1$ levels.  If
$\widetilde{\boldsymbol\theta}^S=(\theta_1^S,\ldots,
\theta_{d-1}^S)^\top$ denotes the free vector, its induced prior is
\begin{equation*}
\widetilde{\boldsymbol\theta}^S\mid\lambda_\theta^S
\sim N_{d-1}\!\left(
\boldsymbol 0,
(\lambda_\theta^S)^{-1}(I_{d-1}+J_{d-1})^{-1}
\right),
\label{eq:reduced-factor-prior}
\end{equation*}
where $J_{d-1}$ is the $(d-1)\times(d-1)$ matrix of ones.  Hence the
corresponding reduced prior precision is
$\lambda_\theta^S(I_{d-1}+J_{d-1})$.

The precision parameters are assigned independent Gamma priors,
\begin{equation*}
\lambda_{\theta(\ell)}^S
\sim
\operatorname{Gamma}(a_\ell,b_\ell),
\qquad S\in\{B,T,G\},
\end{equation*}
where $b_\ell$ is the rate parameter. This construction also applies to
the spatial precision $\lambda_\psi^S$. The same hyperparameter values are
used at all three stages.

\subsection{Matrix representation}
\label{subsec:matrix-representation}

For stage $S$, collect the responses into $\boldsymbol Y^S$ and the free coordinates of the nonspatial parameters, together with the full spatial vector, into $\boldsymbol\theta^S$. Writing the parameters in $L_S$ blocks gives
\begin{equation}
\boldsymbol\eta^S
=
X^S\boldsymbol\theta^S
=
\sum_{\ell=1}^{L_S}
X_{(\ell)}^S\boldsymbol\theta_{(\ell)}^S,
\label{eq:matrix-predictor}
\end{equation}
where $X_{(\ell)}^S$ is the design matrix for block $\ell$. For a constrained one-way factor, the reduced prior precision is $Q_{(\ell)}^S=I+J$. For an interaction block, $Q_{(\ell)}^S$ is the precision induced by its marginal sum-to-zero constraints. For the spatial block, the full vector $\boldsymbol\psi^S$ is retained and $Q_{(\psi)}^S=R$ is singular.

These blocks can be represented by the generalized prior
\begin{equation}
\pi\left(
\boldsymbol\theta_{(\ell)}^S
\mid\lambda_{\theta(\ell)}^S
\right)
\propto
\left(\lambda_{\theta(\ell)}^S\right)^{r_\ell^S/2}
\exp\left\{
-\frac{\lambda_{\theta(\ell)}^S}{2}
(\boldsymbol\theta_{(\ell)}^S)^\top
Q_{(\ell)}^S
\boldsymbol\theta_{(\ell)}^S
\right\},
\label{eq:block-prior}
\end{equation}
where $r_\ell^S=\operatorname{rank}(Q_{(\ell)}^S)$. For a proper nonspatial block, $r_\ell^S$ equals its number of free parameters, whereas $r_\psi=|\Omega|-1$ for the intrinsic spatial block. Although $R$ is singular, the likelihood contribution makes the spatial block's conditional posterior precision positive definite under the observed design.

\subsection{Latent-variable representation and posterior simulation}
\label{subsec:posterior-simulation}

Following the latent-variable data-augmentation strategy of \citet{albert1993} and the normal scale-mixture representation of the logistic distribution developed by \citet{holms2006}, we construct a block Gibbs sampler for posterior inference. Fix a stage $S\in\{B,T,G\}$. For every $i\in\mathcal I_S$, introduce a latent variable $Z_i^S$ and an observation-specific mixing precision $\lambda_i^S$ such that
\begin{equation}
Y_i^S=\mathbf 1\{Z_i^S>0\},
\qquad
Z_i^S\mid\boldsymbol\theta^S,\lambda_i^S
\sim
N\!\left(\eta_i^S,(\lambda_i^S)^{-1}\right),
\qquad
\frac{1}{2}(\lambda_i^S)^{-1/2}\sim\mathsf{KS},
\label{eq:latent-logistic}
\end{equation}
where $\mathsf{KS}$ denotes the Kolmogorov--Smirnov mixing distribution and
\[
\eta_i^S=(x_i^S)^\top\boldsymbol\theta^S.
\]
Marginalizing over $\lambda_i^S$ produces a standard logistic error distribution and therefore recovers the Bernoulli-logistic model in \eqref{eq:stage-response}. The latent variables have different interpretations at the three stages: $Z_i^B$, $Z_i^T$, and $Z_i^G$ represent latent propensities to avoid a block, reach the target conditional on avoiding a block, and score conditional on an unblocked shot reaching the target, respectively.

Conditional on $\boldsymbol\theta^S$ and $\lambda_i^S$, the full conditional distribution of $Z_i^S$ is normal and truncated according to the observed response:
\begin{equation}
Z_i^S\mid\cdots\sim
\begin{cases}
N\!\left(\eta_i^S,(\lambda_i^S)^{-1}\right)
\text{ truncated to }(0,\infty),
&Y_i^S=1,\\[2mm]
N\!\left(\eta_i^S,(\lambda_i^S)^{-1}\right)
\text{ truncated to }(-\infty,0],
&Y_i^S=0.
\end{cases}
\label{eq:latent-update}
\end{equation}
These variables can be sampled efficiently using standard truncated-normal simulation routines.

Let
\[
D_{\lambda^S}
=
\operatorname{Diag}\{\lambda_i^S:i\in\mathcal I_S\},
\]
and let $\boldsymbol\eta_{-(\ell)}^S$ denote the linear predictor excluding the contribution of parameter block $\ell$. Conditional on the latent variables, the mixing precisions, and all other parameter blocks, the full conditional distribution of $\boldsymbol\theta_{(\ell)}^S$ is
\begin{equation}
\boldsymbol\theta_{(\ell)}^S\mid\cdots
\sim
N\!\left(\boldsymbol\mu_{(\ell)}^S,
\Sigma_{(\ell)}^S\right),
\label{eq:block-update}
\end{equation}
where
\begin{align}
\Sigma_{(\ell)}^S
&=
\left\{
(X_{(\ell)}^S)^\top
D_{\lambda^S}X_{(\ell)}^S
+
\lambda_{\theta(\ell)}^S Q_{(\ell)}^S
\right\}^{-1},
\label{eq:block-covariance}\\
\boldsymbol\mu_{(\ell)}^S
&=
\Sigma_{(\ell)}^S
(X_{(\ell)}^S)^\top D_{\lambda^S}
\left(
\boldsymbol Z^S-\boldsymbol\eta_{-(\ell)}^S
\right).
\label{eq:block-mean}
\end{align}
Although $Q_{(\psi)}^S=R$ is singular for the spatial block, the matrix in \eqref{eq:block-covariance} is nonsingular for the observed data because the likelihood contribution identifies the constant component of the spatial field.

The full conditional distribution of the precision associated with parameter block $\ell$ is
\begin{equation}
\lambda_{\theta(\ell)}^S\mid\cdots
\sim
\operatorname{Gamma}\left(
a_\ell+\frac{r_\ell^S}{2},
\;
b_\ell+
\frac{1}{2}
(\boldsymbol\theta_{(\ell)}^S)^\top
Q_{(\ell)}^S
\boldsymbol\theta_{(\ell)}^S
\right),
\label{eq:precision-update}
\end{equation}
where $b_\ell$ is the rate parameter and
\[
r_\ell^S=\operatorname{rank}(Q_{(\ell)}^S).
\]
For a proper nonspatial block expressed in free coordinates, $r_\ell^S$ equals the dimension of that block. For the spatial block,
\[
r_\psi=\operatorname{rank}(R)=|\Omega|-1,
\]
rather than $|\Omega|$, because the ICAR precision matrix has a one-dimensional null space.

Finally, the full conditional distribution of each observation-specific
mixing precision $\lambda_i^S$ does not belong to a standard distribution
family. We sample these variables using the rejection-sampling method of
\citet{holms2006}, with modifications for numerical stability and memory
efficiency. These modifications are important because a separate latent
variable and mixing precision must be generated for every observation in
each risk set, and they improve numerical stability over the entire range of
precision values encountered during posterior simulation.

The Gibbs sampler therefore cycles through the parameter-block precisions, the parameter blocks, the latent Gaussian responses, and the observation-specific mixing precisions. Repeating these updates produces posterior draws for all unknown quantities. The same algorithm is applied separately to Models $B$, $T$, and $G$ using their respective risk sets. Because the three parameter collections have independent priors and share no unknown parameters, their posterior simulations can be performed separately. 

An alternative exact Gaussian augmentation for logistic regression is provided by the Pólya--Gamma representation of \citet{Polson2013}. We retain the Kolmogorov--Smirnov normal-mixture representation because it leads directly to the block Gaussian updates used in our implementation.

\section{Analysis of EPL soccer shots} \label{sec:5}
For the analysis, we compiled EPL shot data spanning the $2014$--$2015$ to
$2024$--$2025$ seasons using the \texttt{worldfootballR} package
\citep{zivkovic2025}. The data include shot location, the foot
used, shot situation, match time and score state, home--away status, team
formation, and the attacking and defending teams. After excluding headers,
own goals, rebounds, and penalties, the final sample contains 82,598 realized
shots, of which 26,521 were blocked and 27,210 of the unblocked shots reached
the target; 7,594 shots resulted in goals. Thus, Model $B$ is fitted to all
82,598 shots, Model $T$ to the 56,077 unblocked shots, and Model $G$ to the
27,210 unblocked shots that reached the target. The overall conversion rate is
9.19\%.

All results below are conditional on a shot having been attempted. They
therefore describe success at successive stages of the post-shot mechanism,
not a team's ability to generate shooting opportunities. Unless stated
otherwise, point estimates are posterior means and intervals are 95\% highest
density intervals (HDIs). We first examine persistent team and player effects,
then the effects of match context, and finally the stage-specific spatial
surfaces.

\subsection{Attacking and defensive team effects} \label{teamstr}

To examine team performance jointly, we combine the attacking and defending effects of the teams at stage \(S\in\{B, T, G\}\) into the bivariate latent profile $(\alpha^S_{1,1}, \alpha^S_{2,1})^\top,\ldots,(\alpha^S_{1,35}, \alpha^S_{2,35})^\top.$ These profiles have stage-specific interpretations. At the blocking stage, \(\alpha_{1,k}^B\) measures the attacking team's ability to produce shots that avoid a block, whereas \(\alpha_{2,k}^B\) measures the defending team's ability to prevent opponents' shots from passing through the defensive screen. The corresponding effects at the targeting and final-conversion stages describe the ability to place unblocked shots on target and convert on-target shots, together with the defending team's ability to prevent these respective outcomes.

\begin{figure}
    \centering
    \includegraphics[width=1\textwidth]{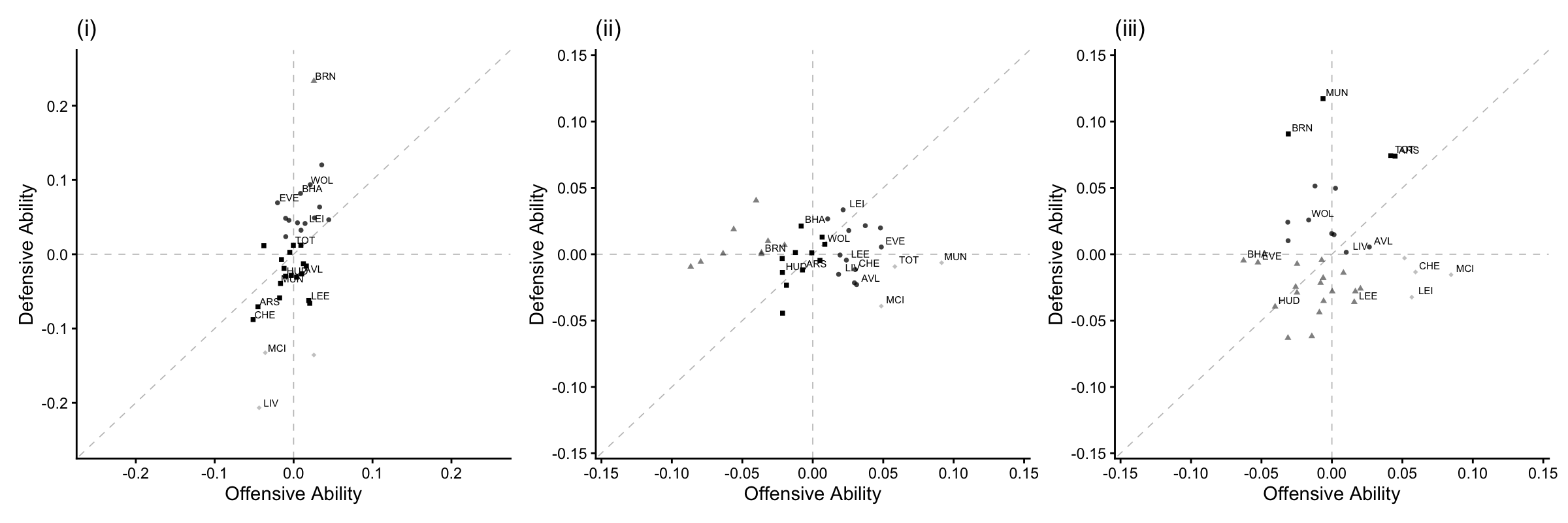}
    \caption{Posterior means of the attacking-team effect (horizontal axis) and defensive
 prevention effect (vertical axis) for (i) avoiding a defensive block,
 (ii) reaching the target conditional on avoiding a block, and (iii) scoring
 conditional on an unblocked shot reaching the target. Larger values indicate
 greater attacking success or defensive prevention at the corresponding
 stage. Dashed horizontal and vertical lines mark the league-average effects
 under the sum-to-zero constraints. Plotting symbols show the stage-specific
 clusters obtained using the posterior-distribution distance in
 equation~\eqref{eq:team-wasserstein}.}
    \label{fig:team-effects}
\end{figure}

We group teams separately at each stage using hierarchical clustering of their posterior distributions. Let \({\vartheta}_k^S\) and \({\Gamma}_k^S\) denote the posterior sample mean and covariance matrix, respectively, of \({\alpha}_k^S = ({\alpha}_{1,k}^S, {\alpha}_{2,k}^S)^\top\). The dissimilarity between teams \(k\) and \(k'\) is defined by
\begin{equation} \label{eq:team-wasserstein}
    \left(\Delta_{k,k'}^S\right)^2
=
\left\|
{\vartheta}_k^S-{\vartheta}_{k'}^S
\right\|_2^2
+
\operatorname{tr}
\left\{
{\Gamma}_k^S+{\Gamma}_{k'}^S
-
2\left[
\left({\Gamma}_k^S\right)^{1/2}
{\Gamma}_{k'}^S
\left({\Gamma}_k^S\right)^{1/2}
\right]^{1/2}
\right\}.
\end{equation}
This expression is the squared \(2\)-Wasserstein distance between the Gaussian distributions having the corresponding posterior means and covariance matrices. Although the marginal posterior distributions of the team effects need not be exactly Gaussian, the resulting moment-based dissimilarity incorporates both differences in estimated abilities and differences in their posterior uncertainty. We apply Ward's minimum-variance linkage separately at each stage using \verb|hclust| in \verb|R| with \verb|method = "ward.D2"|; see \citet{murtagh2014ward}. The stage-specific dendrograms and selected cut
heights are reported in Figure~S1 in the Supplementary Material, while Panels (i)--(iii) of
Figure~\ref{fig:team-effects} display the posterior mean profiles and the resulting clusters.

Figure~\ref{fig:team-effects} shows immediately that team performance is stage-specific: teams
that are effective at producing shots that avoid a block are not necessarily
those that place them on target or convert them into goals. The most pronounced
separation at the blocking stage occurs along the defensive axis in Panel (i).
Burnley is a clear outlier, with posterior mean defensive effect
$\alpha_{2,6}^B=0.23$ (95\% HDI: $[0.15,0.32]$), followed by Hull City
($\alpha_{2,13}^B=0.12$) and Wolverhampton
($\alpha_{2,35}^B=0.09$). By comparison, the attacking effects are more
tightly concentrated, with Nottingham Forest ($\alpha_{1,24}^B=0.05$), Hull
City ($\alpha_{1,13}^B=0.04$), and West Bromwich Albion
($\alpha_{1,33}^B=0.03$) among the teams whose shots are most likely to pass
through the defensive screen after adjustment for the shooter, location,
formation, and match context. These estimates should not be interpreted as
overall defensive rankings, because a team may also prevent opponents from
generating shots, a mechanism outside the present conditional model.

The ordering changes substantially once blocked shots are removed. In Panel
(ii), Manchester United has the largest attacking-team effect on reaching the
target, with posterior mean $\alpha_{1,20}^T=0.09$ (95\% HDI:
$[0.00,0.17]$), followed by Tottenham ($\alpha_{1,31}^T=0.06$), Everton
($\alpha_{1,10}^T=0.05$), and Manchester City
($\alpha_{1,19}^T=0.05$). The defending-team effects at this stage are
considerably more concentrated around zero. Hence, after a shot has passed the
defensive screen, between-team differences appear to arise more strongly from
the attacking side's ability to produce an accurate trajectory than from the
identity of the defending team.

A different contrast emerges at the final-conversion stage in Panel (iii).
Manchester City has the largest attacking effect,
$\alpha_{1,19}^G=0.08$ (95\% HDI: $[-0.02,0.20]$), with Chelsea
($\alpha_{1,8}^G=0.06$), Leicester City ($\alpha_{1,16}^G=0.06$), and West
Ham ($\alpha_{1,34}^G=0.05$) also ranking highly. Manchester United has the
largest defensive goal-prevention effect, $\alpha_{2,20}^G=0.12$ (95\% HDI: $[0.00,0.25]$), followed
by Burnley ($\alpha_{2,6}^G=0.09$), Tottenham
($\alpha_{2,31}^G=0.07$), and Arsenal ($\alpha_{2,1}^G=0.07$).
The joint plot therefore distinguishes several profiles: Manchester City is
predominantly attack-oriented at the final stage, Manchester United is
defense-oriented, and Tottenham combines relatively strong attacking
conversion with strong final goal prevention. Because Model $G$ conditions on
an unblocked shot having reached the target, its defending-team effect is best
interpreted as team-level final goal prevention, which may include
goalkeeping, rather than as general defensive pressure or isolated goalkeeper
ability. Overall, the panels show that team performance is reorganized at
successive stages of the scoring process, a distinction obscured by a single
goal or no-goal response.

\subsection{Defensive-formation effects}
\label{df}

Defensive formation is expected to act most directly at the blocking stage because it represents the broad organization of the defensive screen through which a shot must pass. Nevertheless, Panel~(i) of Figure~\ref{fig:others-B} provides little evidence of systematic differences among the formations in Model \(B\). The posterior means of \(\kappa_l^B\) are all close to zero, their posterior distributions overlap substantially, and the corresponding $95\%$ HDIs generally contain zero. Thus, after accounting for the defending team, shooter, shot location, and match context, the nominal formation label contributes relatively little additional information about whether a shot is blocked.

This finding does not imply that defensive organization is irrelevant to blocking. The recorded formation is a coarse team-level description and does not reveal the positions of individual defenders at the instant of the shot. Moreover, teams can implement the same nominal formation using markedly different defensive lines, levels of compactness, and pressing strategies. Much of this variation may instead be absorbed by the defending team and spatial effects. The weak formation effects therefore suggest that nominal formation alone is an inadequate proxy for the instantaneous defensive screen, rather than that defensive positioning itself has no effect.

The formation effects become somewhat more differentiated at the subsequent stages. In Model \(T\), the \(4\)-\(1\)-\(4\)-\(1\) formation has the smallest estimated defensive effect, approximately \(-0.06\), whereas the pooled ``Other'' category has the largest, approximately \(0.05\). The separation is more pronounced in Model \(G\): the \(4\)-\(1\)-\(4\)-\(1\) has the largest estimated effect, approximately \(0.11\), while the \(3\)-\(5\)-\(2\) has the smallest, approximately \(-0.08\). Under the sign convention in which \(-\kappa_l^S\) enters the linear predictor, a larger value represents stronger prevention of success at the corresponding stage. Thus, the \(4\)-\(1\)-\(4\)-\(1\) is not especially effective at preventing an unblocked shot from reaching the target, but it is associated with lower conversion once the shot is on target.

These later-stage contrasts should be interpreted cautiously. Formation is not a direct measurement of the defensive configuration at the time of the shot, and Models \(T\) and \(G\) are fitted to increasingly selected subsets of attempts. Consequently, the estimated effects may reflect differences in the types of shots that survive the preceding stages, as well as persistent team and goalkeeping characteristics associated with the formations. They represent adjusted stage-specific associations rather than causal effects of changing formation.

\subsection{Player and position effects}
\label{playereff}

\begin{figure}
    \centering
    \includegraphics[width=0.9\textwidth]{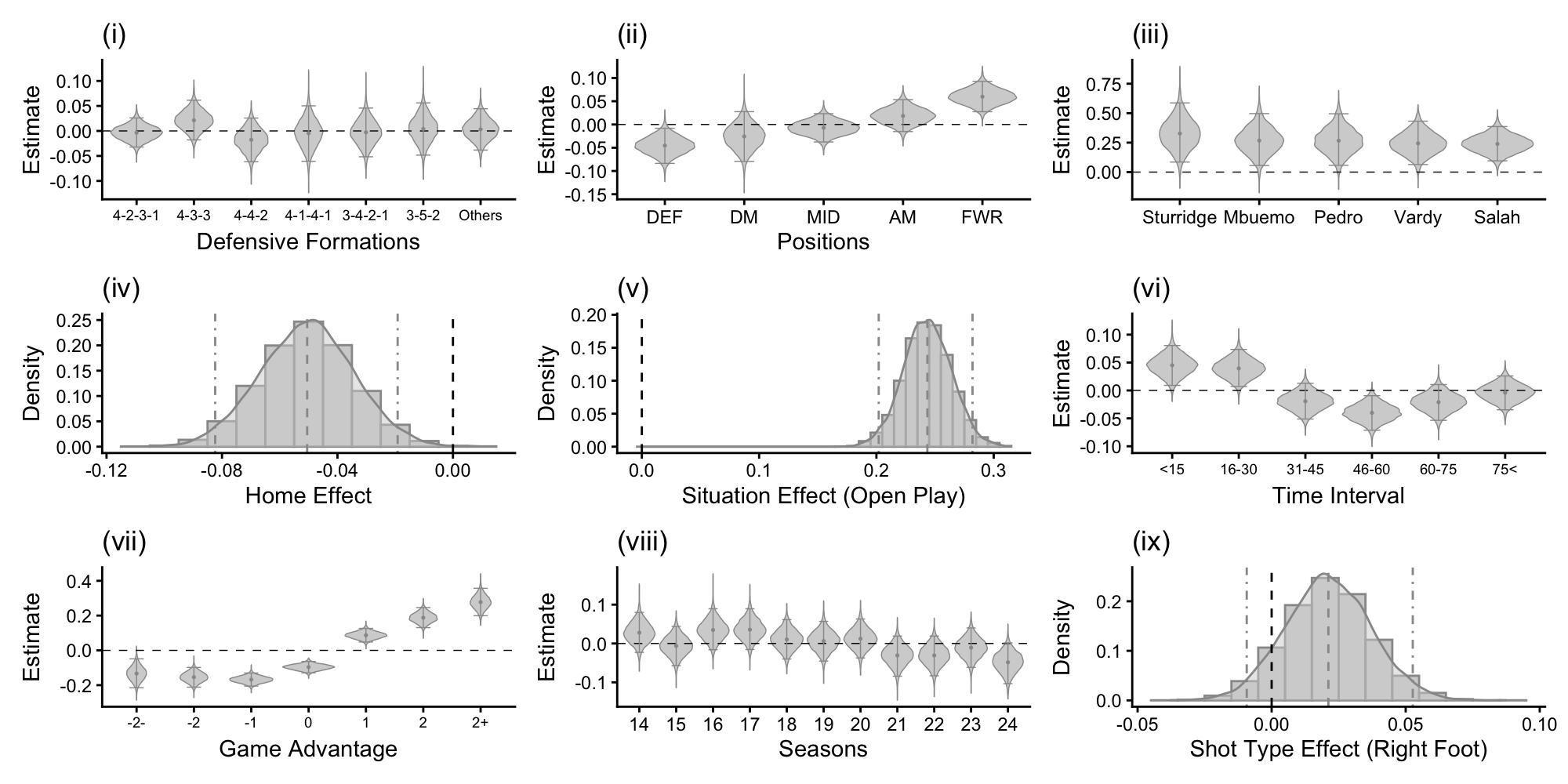}
    \caption{Model \(B\): (i) violin plot of the defensive team formation effect, (ii) violin plot of the position effect, (iii) violin plot of the total effects of the top five EPL players (according to posterior mean), (iv) histogram of the home effect, (v) histogram of the effect of open play, (vi) violin plot of the time effect, (vii) violin plot of the game advantage effect, (viii) violin plot of the seasonal effect, and (ix) histogram of the effect of shot from right foot. The gray dashed vertical line in the histograms and the gray dot in the violin plot indicate the posterior mean. The region between the gray dotted-dashed vertical lines in the histograms and the error bars in the violin plots represents the $95\%$ highest density credible interval.}
    \label{fig:others-B}
\end{figure}

Player effects are modeled hierarchically within playing positions. For stage
$S\in\{B,T,G\}$, the total effect of player $c$ in position $a$ is
\[
\phi_{a,c}^S=\gamma_a^S+\varphi_{a,c}^S,
\]
where $\gamma_a^S$ is the average effect of position $a$ and
$\varphi_{a,c}^S$ is the player's deviation from that positional average.
The position and within-position player effects are separately centered, as
described in Subsection~\ref{subsec:priors-identifiability}. Consequently,
Panels~(ii) of Figures~\ref{fig:others-B}, \ref{fig:others-T}, and \ref{fig:others-G} compare position effects, whereas Panels~(iii) display the five players with the largest posterior mean total effects $\phi_{a,c}^S$. These rankings therefore incorporate both the positional contribution and the individual player's deviation from that position.

The position effects follow a coherent progression through the shot pathway.
In Model $B$, forwards have the largest positive effect on avoiding a block,
with posterior mean $\gamma_5^B=0.06$ (95\% HDI: $[0.03,0.09]$), followed by
attacking midfielders ($\gamma_4^B=0.02$). Defenders
($\gamma_1^B=-0.05$) and defensive midfielders
($\gamma_2^B=-0.03$) have negative effects. A stronger separation appears in
Model $T$: attacking midfielders and forwards have posterior means
$\gamma_4^T=0.17$ and $\gamma_5^T=0.16$, respectively, whereas defenders have
$\gamma_1^T=-0.20$. Thus, among realized shots, players in advanced positions
are more successful both at releasing attempts through the defensive screen
and at placing unblocked attempts on target.

The ordering changes at the final-conversion stage. In Model $G$, attacking
midfielders have the largest position effect ($\gamma_4^G=0.09$), followed by
midfielders ($\gamma_3^G=0.06$) and forwards ($\gamma_5^G=0.02$), while
defenders have the smallest effect ($\gamma_1^G=-0.14$). Defenders as a group
are therefore less effective at converting shots that reach the target, which
is consistent with differences in shooting responsibilities and specialized
finishing ability across playing roles.

The individual rankings, based on posterior means of the total player effects $\phi_{a,c}^S$, provide a more detailed and, in some cases, surprising picture. In Model $B$, the five largest total player effects belong to Daniel Sturridge, Bryan Mbeumo, Pedro, Jamie Vardy, and Mohamed Salah, all predominantly forwards. These effects describe success in producing an attempt that avoids a block. Their concentration at the top may reflect separation from defenders, runs behind the defensive line, rapid release of the shot, and selective shooting from opportunities whose relevant features are not completely recorded. The available shot data do not allow these mechanisms to be distinguished.

At the targeting stage, James Ward-Prowse has the largest estimated total player effect, followed by Son Heung-min, Gylfi Sigurdsson, Chris Basham, and Marcus Rashford. This ranking is consistent with interpreting $\phi_{a,c}^T$ as adjusted shot-placement ability: after controlling for location, situation, team, and other modeled factors, these players' unblocked attempts are especially likely to reach the target. The effect may combine superior placement with selective shooting based on aspects of the opportunity unavailable in the data.

The final-conversion ranking is the most unexpected. Four of the five largest total player effects belong to defenders or fullbacks---Marcos Alonso, Aaron Cresswell, Ashley Young, and Patrick van Aanholt---with Wilfried Zaha completing the group. This does not imply that defenders are generally better finishers: the defender position effect remains negative. Rather, these particular defenders have sufficiently large positive individual deviations to offset their negative positional contribution and place their total effects among the largest across all players. Their Model $G$ observations nevertheless form a highly selected set. A defender typically takes few shots, and still fewer both avoid a block and reach the target; eligible attempts may consequently arise from particularly favorable set pieces, late runs, or other situations not fully captured by the covariates. The wider posterior distributions for several of these players also caution against overinterpreting their precise ordering.

The contrast between position effects and individual rankings illustrates the role of the hierarchical specification. Position effects describe average differences across playing roles, while total player effects combine these positional contributions with individual deviations. Consequently, exceptional players can rank highly even when their position has a negative average effect. More generally, the changing rankings across Models $B$, $T$, and $G$ indicate that avoiding a block, reaching the target, and converting an on-target shot capture different aspects of player performance.

\subsection{Home effect}
\label{hme}

It is widely believed that a ``home effect,'' or home-field advantage, exists in soccer, with teams generally performing better at home than away. According to \cite{moskowitz2011}, soccer exhibits one of the largest average home advantages among major sports, with home winning rates ranging from approximately $60\%$ in Asia and Africa to $69.1\%$ in U.S. Major League Soccer. At the match level, home-field advantage can be studied using models such as the Bradley--Terry model and is often attributed, correctly or otherwise, to crowd influence, familiarity with playing conditions, reduced travel fatigue, and psychological factors.

\begin{figure}
    \centering
    \includegraphics[width=0.9\textwidth]{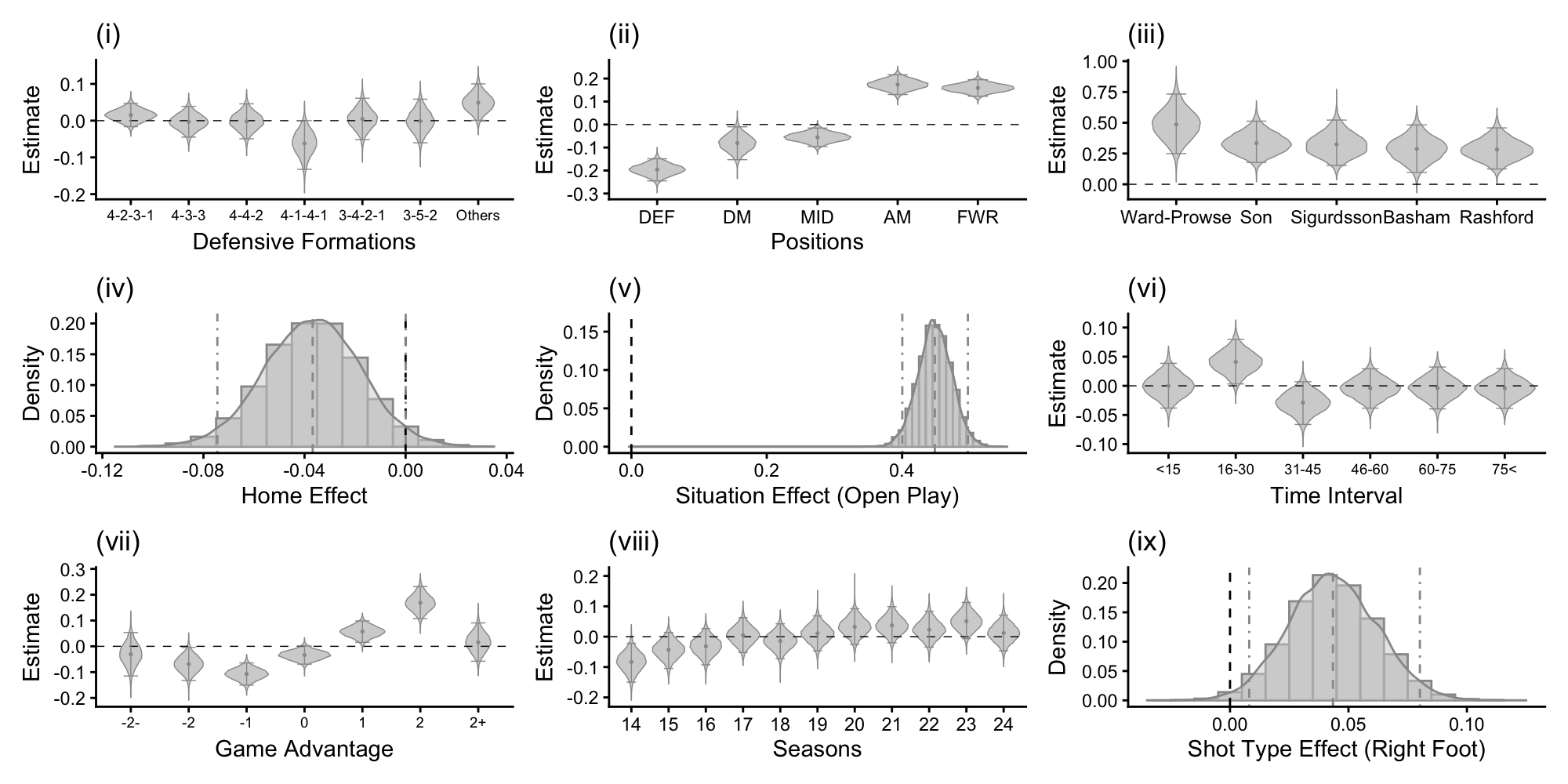}
    \caption{Model \(T\): (i) violin plot of the defensive team formation effect, (ii) violin plot of the position effect, (iii) violin plot of the total effects of the top five EPL players, (iv) histogram of the home effect, (v) histogram of the effect of open play, (vi) violin plot of the time effect, (vii) violin plot of the game advantage effect, (viii) violin plot of the seasonal effect, and (ix) histogram of the right-foot effect. The gray dashed vertical line in the histograms and the gray dot in the violin plot indicate the posterior mean. The region between the gray dotted-dashed vertical lines in the histograms and the error bars in the violin plots represents the $95\%$ highest density interval. For season effects, the x-axis label denotes the year, i.e., $14$ denotes the $2014$-$2015$ season.}
    \label{fig:others-T}
\end{figure}

Panel~(iv) of Figures~\ref{fig:others-B}--\ref{fig:others-G} shows that the posterior means of the home effect are negative at all three stages. The effect is most clearly separated from zero in Model $B$, with posterior mean $\beta_1^B=-0.05$ ($95\%$ HDI: $[-0.08,-0.02]$), indicating that a home-team shot is slightly more likely to be blocked after adjustment for the other modeled factors. The corresponding posterior means in Models $T$ and $G$ are $\beta_1^T=-0.04$ ($95\%$ HDI: $[-0.07,0.00]$) and $\beta_1^G=-0.03$ ($95\%$ HDI: $[-0.08,0.03]$), respectively, although these intervals provide weaker evidence of systematic differences. Thus, home teams do not appear to possess a post-shot advantage in avoiding a block, placing an unblocked shot on target, or converting an on-target shot.

At first glance, these results appear to contrast with the familiar home advantage in match outcomes. The empirical findings, however, help reconcile the two observations. The overall conversion rates for shots taken by home and away teams are nearly identical, at $9.17\%$ and $9.22\%$, respectively, whereas home teams generate approximately $1.20$ times as many shots; see the empirical summaries in the Supplementary Material. This distinction is important because the present models condition on a shot having already occurred and therefore describe post-shot execution rather than opportunity generation. Home teams may adopt a more attacking approach and create more attempts, possibly including marginal opportunities that would not be taken under a more conservative strategy. Even if the probability of success from an individual attempt is similar or slightly lower, the greater shot volume can produce a larger expected number of goals. The results therefore suggest that match-level home advantage is driven
more by opportunity creation and attacking volume than by superior
execution after a shot has been taken, consistent with the findings of
\citet{graham2025win}.

\subsection{Situation effect}

The sequential models reveal a striking reversal in the role of shot situation. Panel (v) of Figures 3–5 displays the centered open-play level effect at each stage. Because the two situation effects satisfy the sum-zero constraint, the corresponding open-play versus set-piece log-odds contrast is \(2\upsilon_0^S\). In Model \(B\), the posterior mean open-play effect is \(\upsilon_0^B = 0.24\) ($95\%$ HDI: [$0.20,0.28$]), indicating that shots from open play are more likely to avoid a defensive block. The effect becomes even larger in Model \(T\), with posterior mean \(\upsilon_0^T = 0.45\) ($95\%$ HDI: [$0.40,0.50$]), so an unblocked shot is also substantially more likely to reach the target when it arises from open play.

These findings are consistent with the contrasting defensive environments of the two situations. Set pieces generally allow the defending team to organize before the shot, position players between the ball and the goal, and construct a defensive wall when appropriate. Consequently, many set-piece attempts are eliminated at the blocking stage, while others fail to reach the target. Open play is more dynamic and may provide clearer shooting lanes before the defense becomes fully organized.

The direction of the effect reverses in Model \(G\). Conditional on the shot having both avoided a block and reached the target, the posterior mean open-play effect is \(\upsilon_0^G = -0.10\) ($95\%$ HDI: [$-0.19,-0.01$]). Thus, among the highly selected set of on-target shots, set-piece attempts are more likely to result in goals than otherwise comparable open-play attempts. This does not contradict the lower overall success of set pieces. Rather, most set-piece attempts fail at one of the first two stages; those that pass through the defensive screen and reach the target form a selected group of particularly well-executed shots, which may be difficult for the goalkeeper to save.

The three estimates therefore describe a filtering mechanism:
\[
\begin{array}{ccl}
\text{avoids a block} &:& \text{open play favored},\\
\text{reaches the target}\mid\text{unblocked} &:& \text{open play strongly favored},\\
\text{scores}\mid\text{unblocked and on target} &:& \text{set piece favored}.
\end{array}
\]
A single goal-versus-no-goal model would combine these opposing effects and obscure the stage at which the advantage or disadvantage of set pieces arises. Penalties remain excluded because they constitute a fundamentally different scoring mechanism and have a highly constrained spatial location.

\subsection{Match-time effects}

Panel (vi) of Figures~\ref{fig:others-B}--\ref{fig:others-G} shows that the association between match time and
shot success differs across stages. In Model $B$, shots taken during the first
30 minutes have positive effects ($\tau_1^B=0.04$ and $\tau_2^B=0.04$),
whereas those taken during 31--45 and 46--60 minutes have negative effects
($\tau_3^B=-0.02$ and $\tau_4^B=-0.04$). Early attempts are therefore
relatively more likely to pass through the defensive screen, while attempts
near the end of the first half and immediately after halftime are more likely
to be blocked. One possible explanation is that defensive structures are less
settled during the opening phase, before teams have fully adjusted to their
opponents' attacking patterns. This interpretation is necessarily tentative,
because the model does not observe the instantaneous positions of defenders.

For Model $T$, the most prominent contrast occurs within the first half. The
probability that an unblocked shot reaches the target is highest during 16--30
minutes ($\tau_2^T=0.04$) and lowest during 31--45 minutes
($\tau_3^T=-0.03$); the remaining intervals lie closer to the stage average.
Together with Model $B$, these estimates identify the middle of the first half
as a comparatively favorable period for producing shots that both escape a
block and reach the target, whereas the final 15 minutes before halftime are
less favorable at both stages.

Model $G$ has a different temporal profile. Conditional on an unblocked shot
reaching the target, the effects are negative during 16--30 and 31--45 minutes
and become positive during the second half, particularly from 60 minutes
onward. Thus, on-target shots later in the match are somewhat more likely to
result in goals. Possible mechanisms include defensive fatigue, substitutions,
more open tactical configurations, and increased attacking urgency. Because
game advantage is included separately, these estimates represent residual
temporal variation beyond the recorded score state, but they should not be
given a causal interpretation.

Overall, there is no single monotone late-game advantage throughout the
scoring mechanism. Early in the match, the relative advantage appears at the
block-avoidance stage; later in the match, it appears primarily at final
conversion. The changing profiles provide further evidence that obstruction,
placement, and conversion respond differently to match context.

\subsection{Game-advantage effect}

\begin{figure}
    \centering
    \includegraphics[width=0.9\textwidth]{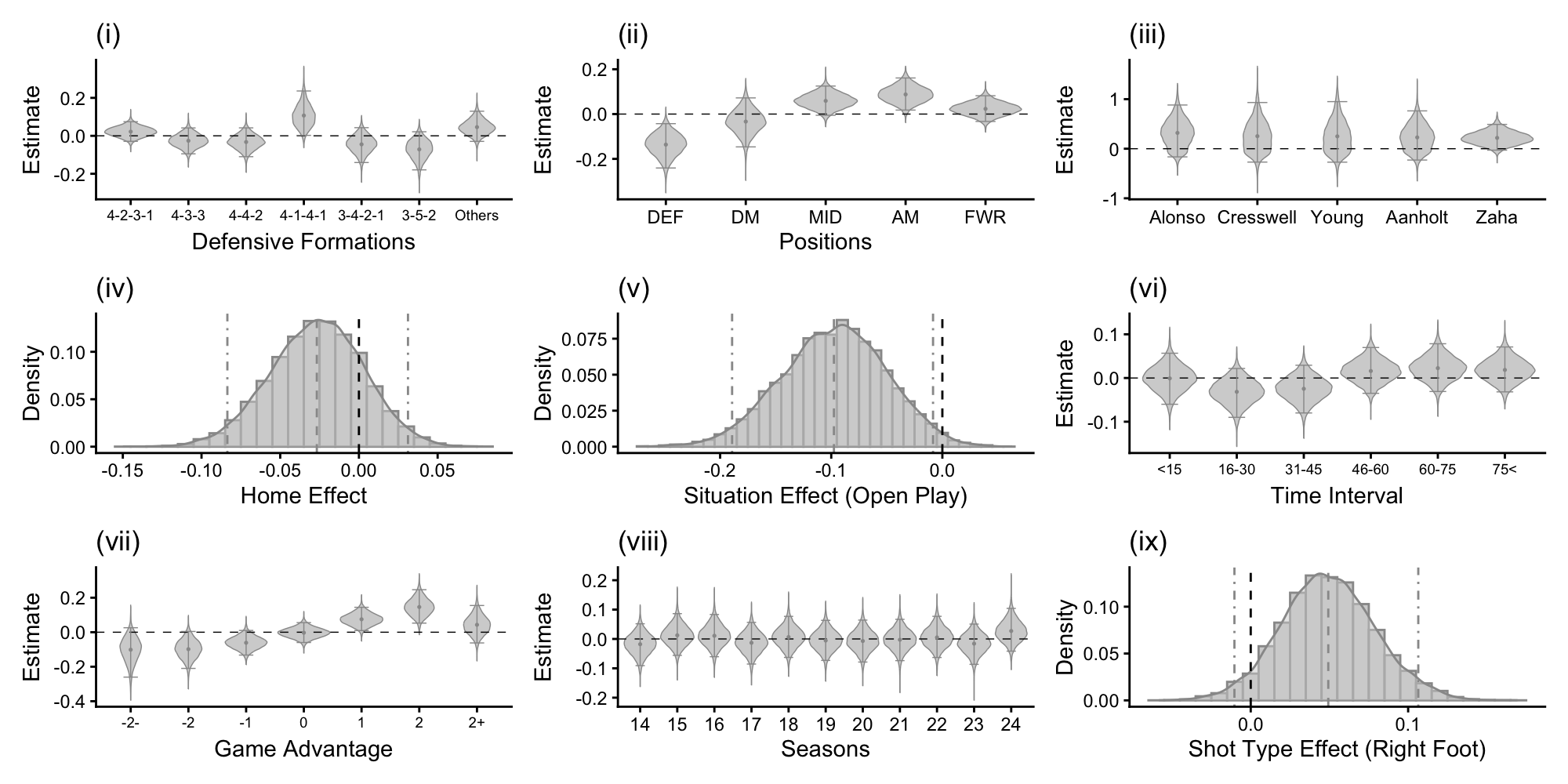}
    \caption{Model \(G\): (i) Violin plot of the defensive team formation effect, (ii) violin plot of the position effect, (iii) violin plot of the total effects of the top five EPL players, (iv) histogram of the home effect, (v) histogram of the effect of open play, (vi) violin plot of the time effect, (vii) violin plot of the game advantage effect, (viii) violin plot of the seasonal effect, and (ix) histogram of the effect of shot from right foot. The gray dashed vertical line in the histograms and the gray dot in the violin plot indicate the posterior mean. The region between the gray dotted-dashed vertical lines in the histograms and the error bars in the violin plots represents the $95\%$ highest density credible interval.}
    \label{fig:others-G}
\end{figure}

A team's scoreline at the time of a shot (denoted as $\nu^S_1,\dots,\nu^S_7$ in Model $S\in \{B, T, G\}$) is consistently associated with success across all three stages. Panel~(vii) of Figures~\ref{fig:others-B}--\ref{fig:others-G} shows a broadly increasing pattern as teams move from trailing to leading. Shots taken by teams that are behind have negative effects, whereas those taken by teams leading by one or two goals have positive effects. The contrast is particularly pronounced in Model \(B\): teams with a two-goal lead produce shots that are substantially more likely to avoid a defensive block than teams trailing by two goals. The same ordering, although somewhat weaker, appears in Models \(T\) and \(G\). Thus, shots taken while leading are also more likely to reach the target and, conditional on reaching it, to result in goals.

These differences should not necessarily be interpreted as a direct psychological benefit of being ahead. Game advantage changes the manner in which both teams play. A trailing team generally attacks more urgently and may attempt shots from situations that remain unfavorable in ways not fully captured by the recorded covariates. At the same time, its opponent may defend more compactly. Conversely, a leading team can be more selective and may generate shots through counterattacks against an opponent committing additional players forward. Consequently, the game-advantage effects may reflect changes in shot selection, defensive organization, and available space, as well as differences in execution.

The effects are less stable for teams leading by more than two goals, especially in Models \(T\) and \(G\), where the estimates return closer to zero and have greater posterior uncertainty. Such match states are relatively uncommon and may involve substantial changes in effort, substitutions, and tactical intensity. The clearest general conclusion is therefore that post-shot success improves as the game state moves from trailing to a lead of approximately two goals, rather than that it increases indefinitely with the size of the lead.

\subsection{Season effect}

Panel~(viii) of Figures~\ref{fig:others-B}--\ref{fig:others-G} presents the stage-specific season effects after adjustment for teams, players, spatial location, and match context. All of the estimates are relatively small compared with the principal player, game-state, and spatial effects. This indicates that the post-shot scoring mechanism remained broadly stable over the eleven EPL seasons considered. Nevertheless, decomposing goal scoring into three stages reveals modest temporal changes that would be concealed in an analysis of terminal goals alone.

For Model \(B\), the effects are slightly positive in several earlier seasons, particularly \(2016\)--\(2017\) (\(\varsigma_3^B = 0.03\)) and \(2017\)--\(2018\) (\(\varsigma_4^B = 0.04\)), and become moderately negative in some of the later seasons. The \(2024\)--\(2025\) season has one of the smallest estimated effects (\(\varsigma_{11}^B = -0.05\)). This pattern suggests a modest decline over time in the probability that a realized shot avoids a block, potentially reflecting changes in defensive organization or shot-blocking behavior.

The targeting model exhibits the opposite broad tendency. Model \(T\) has negative effects in the earliest seasons and generally positive effects from approximately \(2019\)--\(2020\) onward. Thus, conditional on escaping a block, shots in the more recent seasons appear somewhat more likely to reach the target. These changes may reflect improvements in shot selection, placement, or technical execution, although the season effects cannot isolate a particular mechanism.

By contrast, the Model \(G\) season effects remain tightly concentrated around zero, with no sustained increasing or decreasing pattern. Once a shot has passed through the defensive screen and reached the target, its probability of beating the goalkeeper appears remarkably stable across seasons. Taken together, the results suggest that the earlier stages of the shot pathway may have evolved modestly—with more resistance at the blocking stage but better placement among unblocked attempts—while final conversion has changed little. The opposing changes in Models \(B\) and \(T\) may also help explain the relative stability of aggregate shot-conversion rates over time.

\subsection{Shot-foot effect}
\label{he}

Panel~(ix) of Figures~\ref{fig:others-B}--\ref{fig:others-G}
displays the posterior distribution of the
right-foot level effect $\xi_0^S$ at each stage. Recall from
\eqref{eq:spatial-stage} that the left-footed surface is obtained by
reflecting the underlying field, while $\xi_h^S$ supplies a global foot-level
shift. Thus, $\xi_0^S$ does not by itself describe the complete difference
between left- and right-footed shots at a fixed location; that difference also
depends on the values of the reflected spatial field. Under the sum-to-zero
constraint $\xi_0^S+\xi_1^S=0$, the global right-versus-left log-odds contrast,
after accounting for reflection, is $2\xi_0^S$.

The main shot-foot effect is weakest at the blocking stage. In Model $B$,
$\xi_0^B=0.02$ (95\% HDI: $[-0.01,0.05]$), providing little evidence of a
systematic right-foot shift in the probability of avoiding a block. The effect
is clearer in Model $T$, where $\xi_0^T=0.04$ (95\% HDI: $[0.01,0.08]$).
Thus, after allowing for the reflected spatial surface, right-footed unblocked
shots are more likely to reach the target.

The posterior mean is also positive and somewhat larger in Model $G$,
$\xi_0^G=0.05$, although its wider 95\% HDI, $[-0.01,0.11]$, includes zero.
The estimate therefore suggests a possible right-foot shift in final
conversion, but the smaller Model $G$ risk set leaves greater uncertainty.
These effects may partly reflect that right-footed attempts are more often
taken with a player's preferred foot; because preferred-foot information is
not observed, they should not be interpreted as evidence of an intrinsic
superiority of the right foot.

Overall, the estimated global shot-foot shift is more prominent in Models $T$
and $G$ than in Model $B$, with the strongest posterior evidence occurring at
the targeting stage. The visibly similar left- and right-footed Model $G$ maps
do not contradict this result. Reflection is imposed by construction at every
stage; it produces little visible lateral change when the estimated underlying
field is itself approximately symmetric about the center line. The global
shift $\xi_h^G$ and the lateral shape of $\psi^G$ are separate features of the
model.

\subsection{Spatial effects}

Spatial location is central to all three models, but its interpretation changes
across the stages of shot success.  We partition $\Omega$ using $d_{\text{len}} = 57$ and $d_{\text{wdt}} = 74$, resulting in cells approximately one square yard in size. If higher resolution is desired, the analysis can be repeated with larger values of $d_{\text{len}}$ and $d_{\text{wdt}}$. Here, we focus on results from fitting the spatial models in equations~\eqref{eq:spatial-stage}--\eqref{eq:icar-conditionals}, using first-order intrinsic autoregressions with
\[
\text{E} ( \psi_{u,v}^S|\cdots) = \frac{1}{4} \{ (\psi_{u-1,v}^S + \psi_{u+1,v}^S) + (\psi_{u,v-1}^S + \psi_{u,v+1}^S) \},  \quad  \text{Var}(\psi_{u,v}^S|\cdots) = \frac 1 {4\lambda_\psi^S},\; S\in \{B,T,G\}.
\]
Other models (e.g., second-order intrinsic autoregressions with eight neighbors) yield essentially the same results.

\begin{figure}
    \centering
    \includegraphics[scale=0.25]{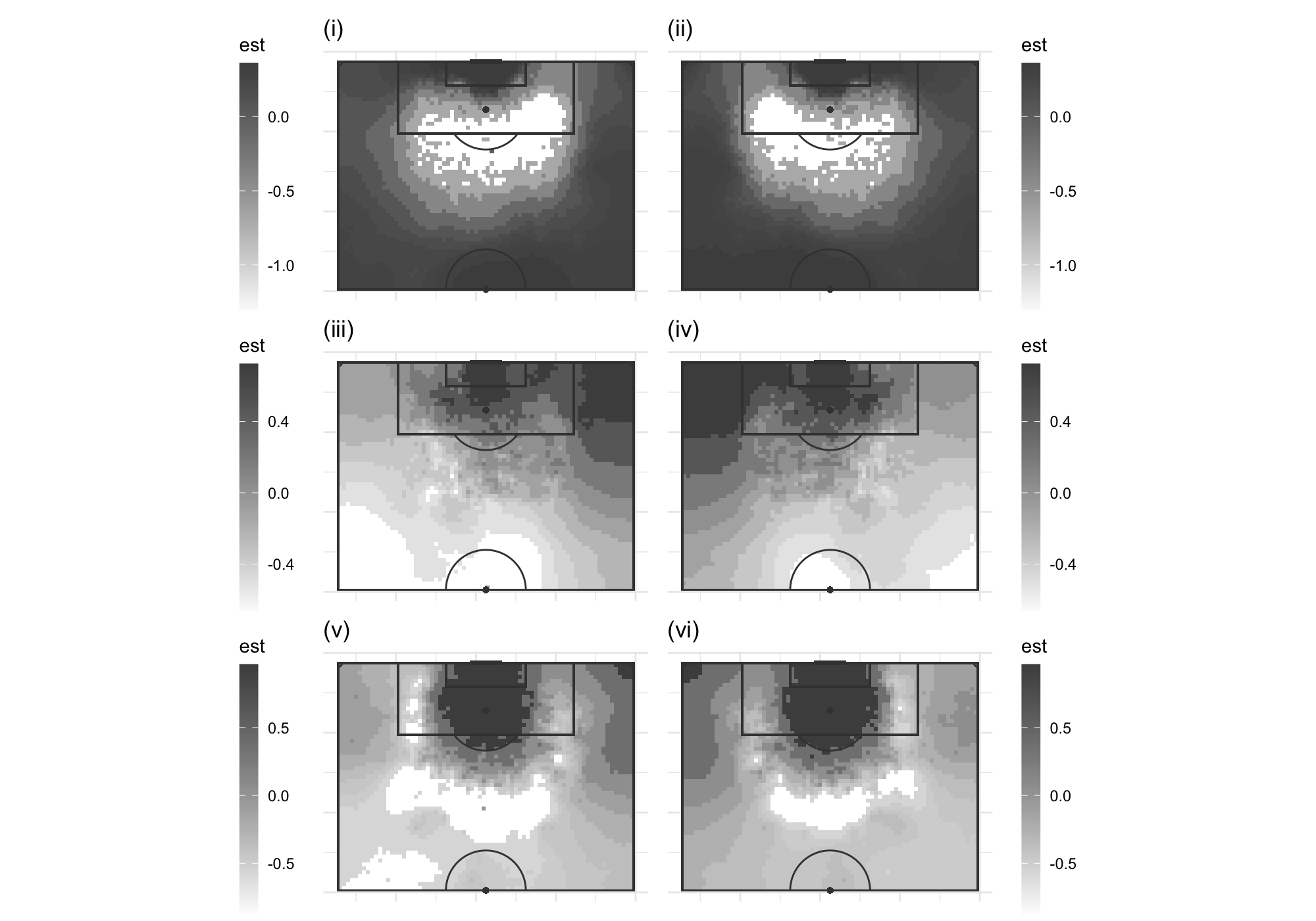}
\caption{Posterior mean levels of the stage- and foot-specific spatial
effects $\rho_{h,u,v}^S$. Panels~(i)--(ii) correspond to Model~$B$, the
probability that a realized shot avoids a defensive block;
Panels~(iii)--(iv) correspond to Model~$T$, the probability that an
unblocked shot reaches the target; and Panels~(v)--(vi) correspond to
Model~$G$, the probability that an unblocked, on-target shot results in
a goal. The first and second columns show left- and right-footed shots,
respectively. Darker shades indicate larger contributions to the log odds
of success at the corresponding stage. Because the ranges of the spatial
effects differ across the three models, each row uses its own grayscale
scale.}
\label{fig:spatial}
    \label{fig:spatial_main}
\end{figure}

Figure~\ref{fig:spatial_main} presents posterior mean levels of $\rho_{h,u,v}^S$. The first and
second columns correspond to left- and right-footed shots, and the rows
correspond to Models $B$, $T$, and $G$. Darker regions indicate larger
contributions to the log odds of stage-specific success. Posterior means and
variances of the underlying fields $\boldsymbol\psi^B$,
$\boldsymbol\psi^T$, and $\boldsymbol\psi^G$ are reported in Figure~S2 in the Supplementary Material.

The spatial pattern for avoiding a block, shown in Panels (i)--(ii), differs
noticeably from the patterns at the subsequent stages. The light region through
the central area near the penalty arc and the front of the penalty area
indicates a relatively low probability that a shot passes through the
defensive screen. These are areas in which defenders are commonly positioned
between the shooter and the goal. Shots from wider or more distant locations
have larger block-avoidance effects and are therefore less likely to be
intercepted before their trajectories can be observed. This does not imply
that they have higher overall scoring probability.

Models $T$ and $G$, displayed in Panels (iii)--(vi), have more similar large-scale
spatial structures. In both models, the spatial contribution is generally
largest in the central region near the goal and decreases as the shot moves
away. At the targeting stage, the left- and right-footed surfaces display a
pronounced reflected lateral pattern: left-footed shots have larger effects on
the right side of the field, whereas right-footed shots have larger effects on
the left. This is consistent with an inward shooting angle and indicates that
the relationship between location and placement of an unblocked shot depends
on the foot used. In Model $G$, the underlying field is more nearly symmetric
about the center line; reflecting it therefore yields visually similar
left- and right-footed surfaces, apart from their estimated global foot-level
shift.

The maps also show that the spatial effects do not vary monotonically with
distance or shooting angle. Moving away from the goal initially reduces the
targeting and conversion effects, but the decline weakens, and in some
peripheral regions partially reverses, at very long distances or acute angles.
This feature requires cautious interpretation because Models $T$ and $G$ are
fitted to selected risk sets. A long-distance attempt entering Model $G$ is
not a typical long-distance shot: it has already avoided a block and reached
the target. Apparent increases in peripheral regions may therefore reflect
selection of unusually well-struck attempts or unrecorded shot characteristics;
they do not imply that increasing the shooting distance causally improves the
probability of scoring.

Finally, the posterior variance maps in Figure~S2 in the Supplementary Material show the
expected relationship between uncertainty and the spatial density of eligible
shots. Posterior uncertainty is lowest in and around the penalty area, where
shots are most frequent, and increases near the field boundaries and at
greater distances. It is most pronounced in Model $G$, which is estimated from
the smallest risk set. Reporting posterior uncertainty is therefore
particularly important when interpreting fine-scale features of the
final-conversion surface.

\subsection{Home interaction effects}
\label{subsec:home-interactions}

\begin{figure}
    \centering
    \includegraphics[width=0.85\textwidth]{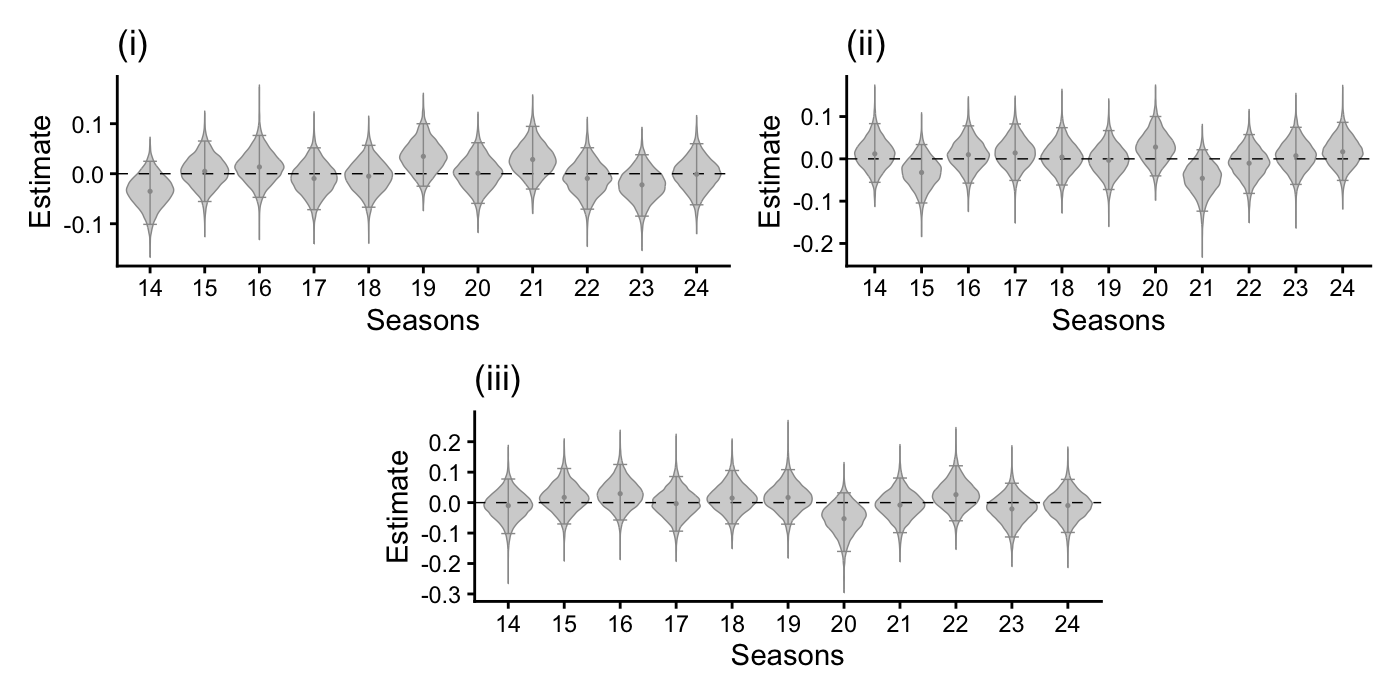}
    \caption{Posterior distributions of the stage-specific home-by-season
    interaction effects $\vartheta_{1,s}^S$. Panels~(i)--(iii) correspond
    to Models~$B$, $T$, and $G$, respectively. Positive values indicate
    that the home contribution to the log odds of success in a given
    season exceeds its average across seasons, whereas negative values
    indicate a smaller contribution. The points and vertical intervals
    represent posterior means and $95\%$ HDIs, respectively, and the
    horizontal dashed line marks zero. Here the x-axis label denotes the year, i.e., $14$ denotes the $2014$-$2015$ season.}
\label{fig:int}
\end{figure}

Figure~\ref{fig:int} presents the posterior distributions of the
home-by-season interactions $\vartheta_{m,s}^S$ for Models $B$, $T$, and
$G$ in Panels~(i)--(iii), respectively. Because these interactions are
centered over seasons, they describe seasonal deviations from the average
home effect. The effects are generally modest, but their patterns differ
across stages. The largest positive deviation in Model $B$ occurs in
$2019$--$2020$ ($\vartheta_{1,6}^B = 0.03$), whereas the largest negative
deviations in Models $T$ and $G$ occur in $2021$--$2022$
($\vartheta_{1,8}^T = -0.05$) and $2020$--$2021$
($\vartheta_{1,7}^G = -0.05$), respectively. Thus, there is no uniform
temporal pattern in the post-shot home effect across the three stages.
Although the Model $G$ decline coincides with the season most affected by
attendance restrictions, the absence of a corresponding change across all
three stages cautions against interpreting it as a general crowd effect.

The home-by-attacking-team and home-by-defending-team interactions,
$\varrho_{1,1,k}^S$ and $\varrho_{2,1,j}^S$, are reported in Figure~S3 of the supplementary material. They indicate some
team-level heterogeneity, particularly at the final-conversion stage, but
do not alter the principal conclusions from the team main effects.
Although many individual interaction estimates are small,
Section~\ref{sec:6} shows that removing the interaction structure
increases both log loss and Brier score for all three prediction tasks.
We therefore retain the interactions in the full model.

\section{Predictive comparison}
\label{sec:6}

The predictive comparison serves two purposes. First, it assesses whether the full hierarchical specification improves prediction relative to simpler alternatives. The full model includes contextual variables together with home-by-season and home-by-team interactions. Although the posterior analysis describes their stage-specific associations, held-out prediction provides a complementary assessment of whether retaining this structure improves predictive performance. Second, we compare the three-stage model with xG, a widely used benchmark for predicting the terminal goal outcome.

We compare the full model with two simpler specifications. The first removes all interaction terms from Models $B$, $T$, and $G$. The second further removes the shot-foot effect from Model $B$ and the defensive-formation effects from Models $T$ and $G$. This additional reduction provides a sensitivity analysis of retaining shot foot at the blocking stage and formation beyond that stage. Together, these comparisons assess whether the specified simplifications can reduce model complexity without sacrificing predictive performance.

The data are randomly divided into training ($75\%$) and test ($25\%$)
sets, and all proposed models are fitted using only the training data. Let
$\widehat p_{B,i}$, $\widehat p_{T,i}$, and $\widehat p_{G,i}$ denote the
estimated probabilities that shot $i$ avoids a block, reaches the target
conditional on avoiding a block, and results in a goal conditional on
reaching the target, respectively. The corresponding goal probabilities
are
\[
\widehat p_i^{\mathrm{all}}
=
\widehat p_{B,i}\widehat p_{T,i}\widehat p_{G,i},
\qquad
\widehat p_i^{\mathrm{unblocked}}
=
\widehat p_{T,i}\widehat p_{G,i},
\qquad
\widehat p_i^{\mathrm{target}}
=
\widehat p_{G,i}.
\]
These are evaluated on all test shots, unblocked test shots, and unblocked
on-target test shots, respectively. Thus, the three comparisons evaluate
the complete shot process, the process after block avoidance, and final
conversion among shots that reach the target.

We also compare these predictions with the xG scores provided by
Understat. Because the three risk sets have different goal rates, the
Understat scores are recalibrated separately for each prediction task.
Let $q_i$ denote the original xG score and let $\mathcal R$ denote the
relevant risk set. Using the corresponding training subset, we fit
\[
\operatorname{logit}
\Pr(Y_i=1\mid q_i,i\in\mathcal R)
=
a_{\mathcal R}
+
b_{\mathcal R}\operatorname{logit}(q_i),
\]
and evaluate the resulting probabilities on the corresponding test
subset. Thus, the calibration parameters are estimated without using the
test outcomes.

\begin{table}
\centering
\caption{Held-out predictive performance of the proposed models and
separately calibrated Understat xG scores. LLS denotes log loss and BS
denotes Brier score; smaller values indicate better predictive
performance.}
\label{tab:comp}
\resizebox{0.6\columnwidth}{!}{%
\begin{tabular}{@{}lcccccc@{}}
\toprule
\multirow{2}{*}{Model}
& \multicolumn{2}{c}{All shots}
& \multicolumn{2}{c}{Unblocked shots}
& \multicolumn{2}{c}{On-target shots} \\
\cmidrule(lr){2-3}\cmidrule(lr){4-5}\cmidrule(l){6-7}
& LLS & BS & LLS & BS & LLS & BS \\
\midrule
Full model       & 0.262 & 0.074 & 0.337 & 0.101 & 0.502 & 0.166 \\
No interactions  & 0.268 & 0.075 & 0.346 & 0.104 & 0.521 & 0.172 \\
Reduced model    & 0.268 & 0.075 & 0.346 & 0.104 & 0.522 & 0.172 \\
Calibrated xG    & 0.248 & 0.069 & 0.328 & 0.097 & 0.506 & 0.166 \\
\bottomrule
\end{tabular}%
}
\end{table}

Table~\ref{tab:comp} supports the full specification. Removing the
interaction terms increases both log loss and Brier score for all three
prediction tasks. Further removing the shot-foot effect from Model $B$
and defensive formation from Models $T$ and $G$ produces no improvement.
Thus, although many individual effects are modest, the richer
specification improves held-out prediction as well as providing the
stage-specific interpretations used in the analysis.

The comparison with xG gives a different perspective. For all realized
shots, calibrated xG has lower log loss and Brier score. The difference
becomes smaller after conditioning on block avoidance: the log losses are
$0.337$ and $0.328$, and the Brier scores are $0.101$ and $0.097$, for
the full model and calibrated xG, respectively. Among unblocked shots that
reach the target, the two methods have essentially the same predictive
performance. The full model has a slightly lower log loss, $0.502$
compared with $0.506$, while both methods have Brier score $0.166$. 
The full model is competitive with xG after
block avoidance and, at the final-conversion stage, has essentially the same predictive performance, with a slightly lower log loss.

The two approaches also provide different information. xG predicts the
terminal outcome of a realized shot, so blocked shots, misses, and saves
are combined into the same no-goal outcome. The proposed model instead
separates block avoidance, targeting, and final conversion and estimates
player, team, formation, contextual, and spatial effects at each stage.
More generally, short-horizon prediction may be improved by conditioning
on information close to the shot outcome, such as shot placement,
trajectory, or defensive configuration. Such variables may themselves
reflect player or team ability, so conditioning on them can absorb part
of the effects one seeks to understand.

The Understat scores should be viewed as an external benchmark because
their training data and full set of predictors are not available. We
therefore cannot rule out overlap with our test period or attribute
differences in predictive performance to particular covariates or modeling
choices. The comparison is nevertheless informative: it supports the full
specification over simpler alternatives and shows that the stage-specific
decomposition can be retained without a substantial loss of predictive
performance relative to xG. 

\section{Discussion}
\label{sec:8}

This paper develops a spatial hierarchical model for soccer shot
outcomes with three successive stages: avoiding a defensive block,
reaching the target, and final conversion. The goal probability is the
product of the three corresponding conditional probabilities, giving
player, team, formation, contextual, and spatial effects separate
interpretations at each stage. The EPL analysis shows that these effects
can change across the shot process. Team and player effects differ across
the three stages, strong defensive blocking does not necessarily imply
strong final goal prevention, and the spatial patterns also vary by
stage. Formation is most naturally interpreted at the blocking stage, but
its estimated effects are modest after adjustment for team, player,
location, and match context. This suggests that nominal formation is only
a coarse measure of the defensive organization present when a shot is
taken. The three-stage model therefore retains information that is lost
when blocked shots, misses, and saves are combined into a single no-goal
outcome. In practice, this decomposition could support stage-specific
evaluation rather than relying only on a single terminal goal probability.
This allows analysts to distinguish whether player or team differences
arise mainly from avoiding blocks, reaching the target, or final
conversion, which can inform player assessment and defensive analysis.

The analysis is conditional on a shot having been taken and does not model
the full process of opportunity creation. The data also lack complete
information on defender, teammate, and goalkeeper positions and do not
directly measure defensive pressure. The estimated effects should therefore
be interpreted as stage-specific differences after accounting for the other
variables in the model. Player and team effects are treated as persistent
across seasons and represent average stage-specific abilities rather than
season-specific form. Allowing these effects to vary over time is a natural
extension, although player-by-season effects would be difficult to estimate
because many players, especially defenders and midfielders, take relatively
few shots and the data become still sparser at the targeting and
final-conversion stages. Freeze-frame or tracking data could provide more
direct information on defensive pressure, shooting lanes, and goalkeeper
position. With richer spatial and temporal data, the model could also be
extended to study the creation of shooting lanes, defensive gaps, and shot
opportunities together with the later blocking, targeting, and conversion
stages, or more generally to complete attacking sequences.

The predictive comparison provides a useful additional perspective.
xG is designed primarily to predict whether a realized shot becomes a
goal, and therefore reduces blocked shots, misses, and saves to the same
terminal no-goal outcome. More generally, post-shot prediction can be
sharpened by conditioning on information close to the outcome, such as
shot placement, trajectory, or defensive configuration. Such variables
may themselves reflect player or team ability, so conditioning on them
can absorb part of the effects one seeks to understand. The proposed
model instead retains the intermediate outcomes and allows us to study
where along the shot process these differences arise. Held-out prediction
favors the full hierarchical specification over the simpler models. Its
performance is also close to calibrated xG after block avoidance, and at
the final-conversion stage the two methods are nearly indistinguishable,
with a slightly lower log loss for the proposed model. Thus, the
stage-specific decomposition provides richer inference without a
substantial loss of predictive performance.

\section*{Data and code availability}

The data and R code used in this paper are publicly available at
\href{https://github.com/mondal0/soccer-shot-analysis}{GitHub}.
The repository contains the processed shot-level data for the 82,598 English
Premier League shots analysed in Section~4, compiled from the
\texttt{worldfootballR} package \citep{zivkovic2025}. It also contains the
Gibbs sampler for Models B, T and G (Section~3.6), including the Rcpp
implementation of the Kolmogorov--Smirnov mixing-precision sampler, and the
scripts that produce the posterior summaries and figures reported in
Section~4 and the Supplementary Material. The posterior draws from the fitted
models are too large for the repository and can be downloaded from the link
given in the repository's \texttt{README} file.

\section*{Acknowledgements}
The work is supported in part by NSF Awards DMS-2217007 and DMS-2603940.

\bibliographystyle{cas-model2-names}
\bibliography{reference}

\clearpage

\section*{Additional tables and Figures}
$ $
\begin{figure}[h]
    \centering
    \includegraphics[width=0.78\textwidth]{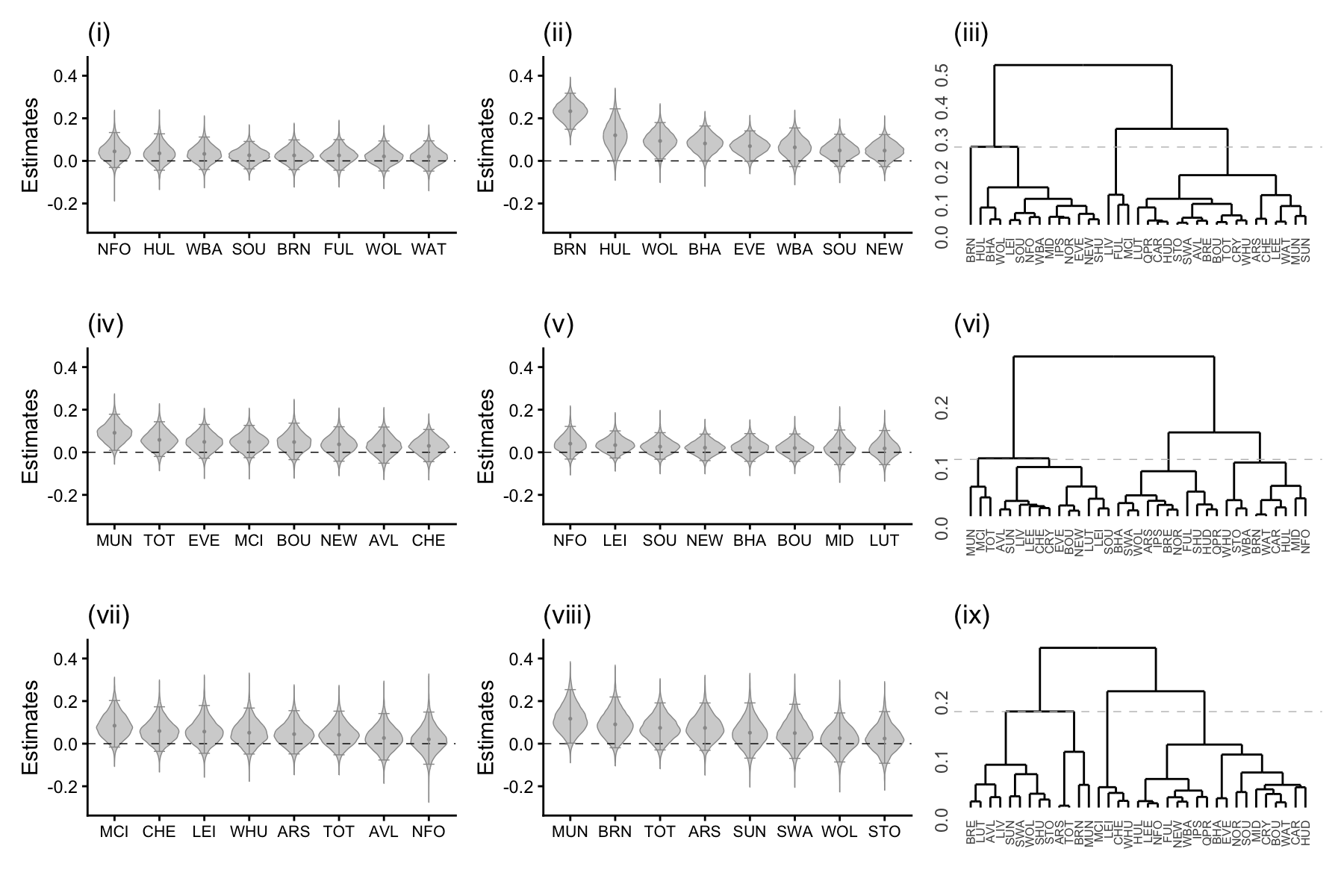}
    \caption{Posterior distributions and hierarchical clustering of the stage-specific attacking and defending team effects. Panels~(i)--(iii), (iv)--(vi), and (vii)--(ix) correspond to Models~$B$, $T$, and $G$, respectively. The first and second columns display the eight teams with the largest posterior mean attacking effects, $\alpha_{1,k}^S$, and defending effects, $\alpha_{2,j}^S$, respectively. Points and vertical intervals denote posterior means and $95\%$ HDIs, and the horizontal dashed lines mark zero. The third column presents the Ward hierarchical-clustering dendrograms obtained from the joint posterior distributions of the attacking and defending effects; the gray dashed lines indicate the heights used to form the final clusters.}
\end{figure}

$ $
\begin{figure}
    \centering
    \includegraphics[width=1\textwidth]{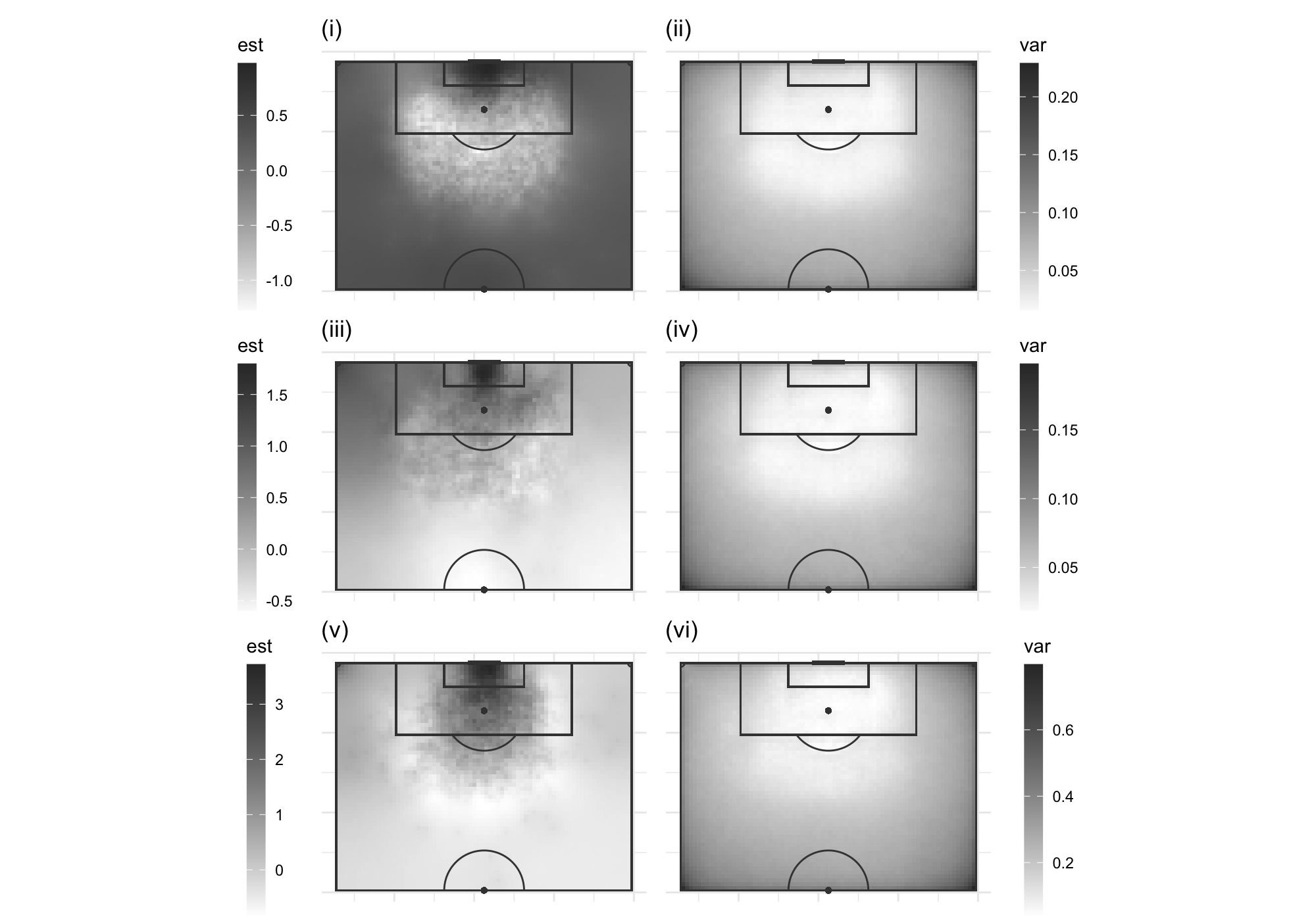}
    \caption{Posterior means and variances of the stage-specific latent spatial fields $\psi_{u,v}^S$. Panels~(i)--(ii), (iii)--(iv), and (v)--(vi) correspond to Models~$B$, $T$, and $G$, respectively. The first column displays posterior means, representing spatial contributions to the log odds of success at the corresponding stage, and the second column displays posterior variances. Darker shades indicate larger posterior means in the first column and greater posterior uncertainty in the second. All shot locations are oriented toward the common attacking direction, with the opponent's goal shown at the top. Because the effects and uncertainties have different ranges across models, each row uses its own grayscale scale.}
\end{figure}

\newpage
\begin{figure}
    \centering
    \includegraphics[width=0.8\textwidth]{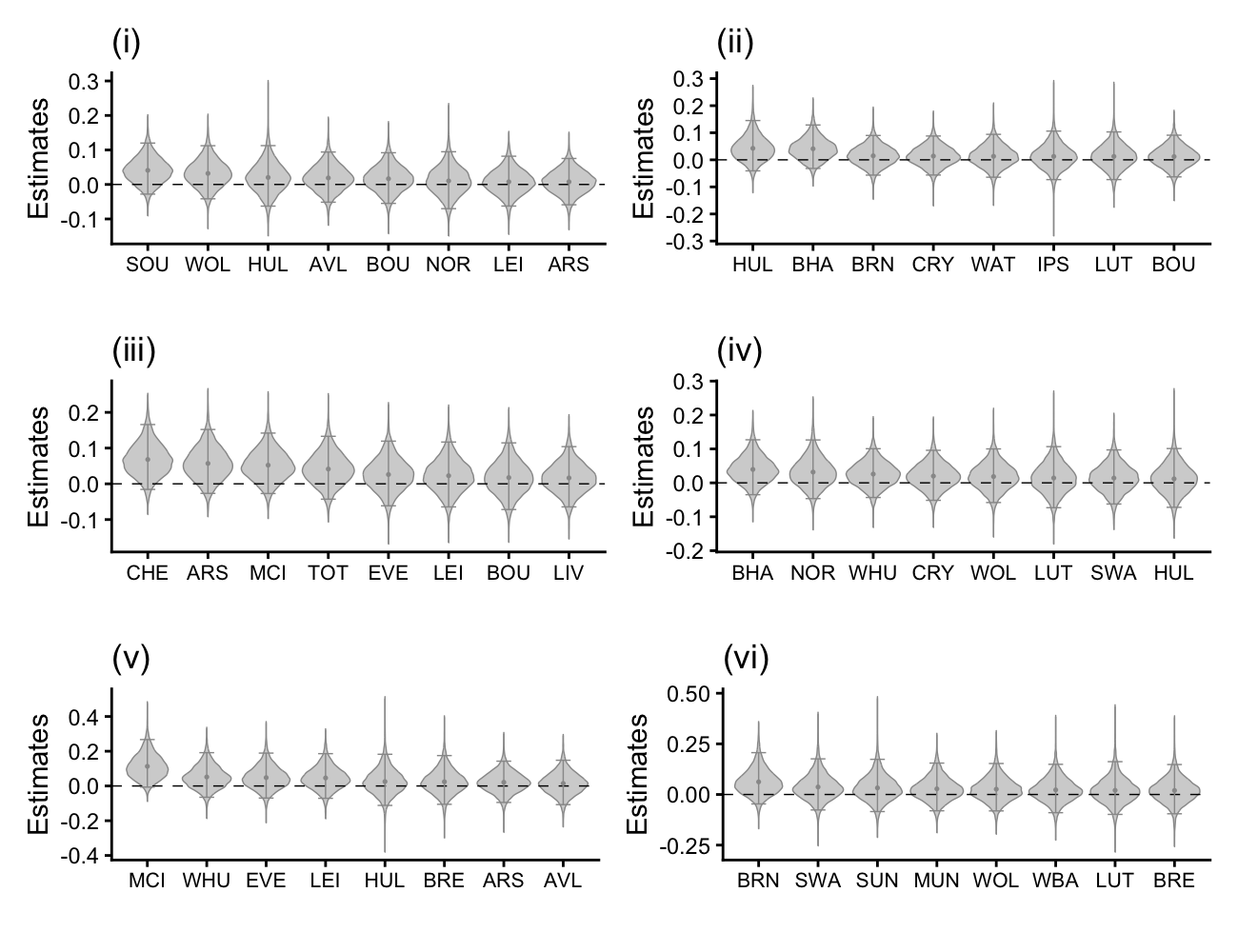}
    \caption{Posterior distributions of the stage- and team-specific home interaction effects. Panels~(i)--(ii), (iii)--(iv), and (v)--(vi) correspond to Models~$B$, $T$, and $G$, respectively. The first and second columns display the interactions associated with the attacking team, $\varrho_{1,1,k}^S$, and the defending team, $\varrho_{2,1,j}^S$, respectively. The displayed teams are those with the eight largest posterior mean effects in each panel; points and vertical intervals denote posterior means and $95\%$ HDIs.}
\end{figure}

\begin{figure}
    \centering
    \includegraphics[width=1\linewidth]{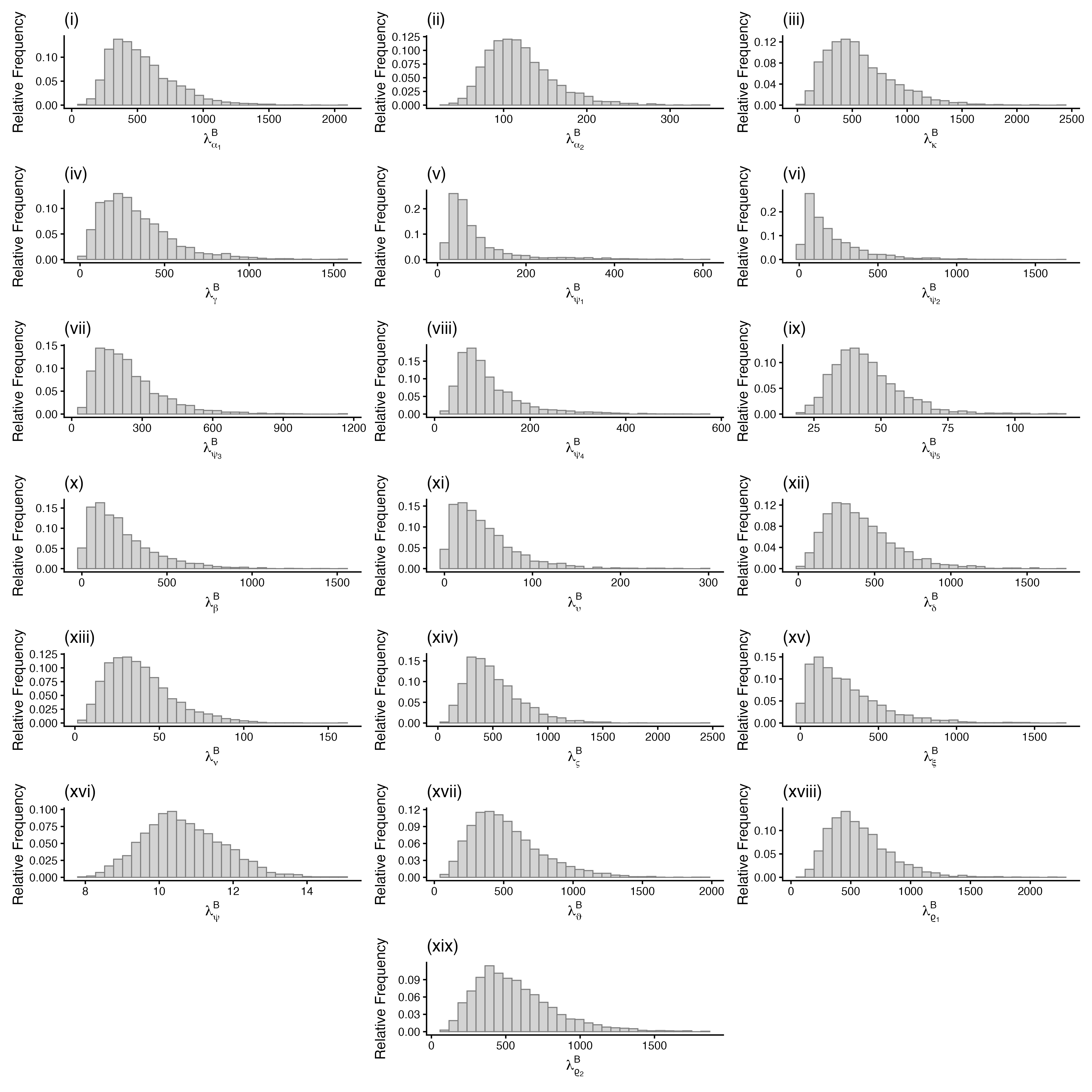}
    \caption{Histogram of the precision parameters from model $B$ in the main manuscript.}
\end{figure}

\newpage
\begin{figure}
    \centering
    \includegraphics[width=1\linewidth]{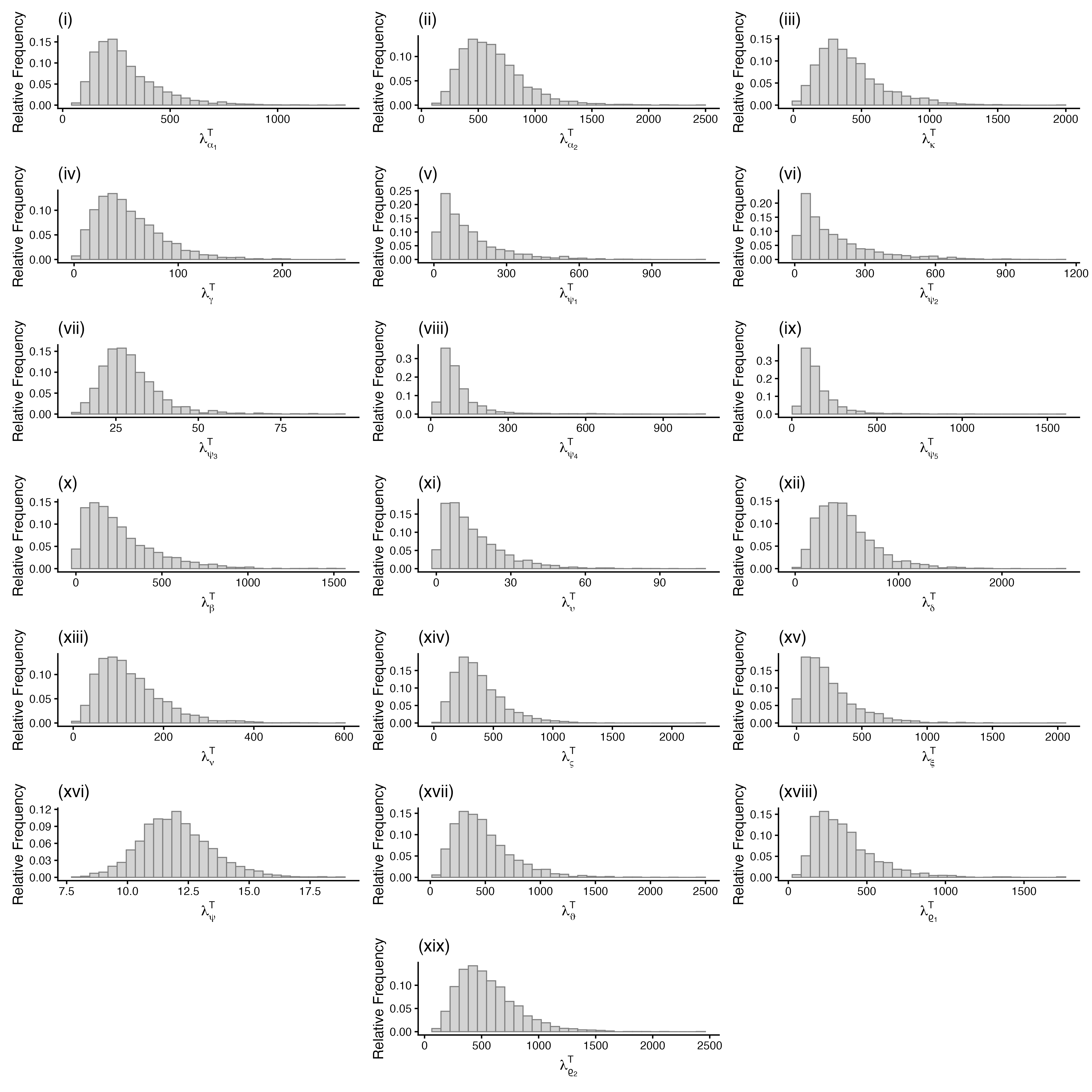}
    \caption{Histogram of the precision parameters from model $T$ in the main manuscript.}
\end{figure}

\newpage
\begin{figure}
    \centering
    \includegraphics[width=1\linewidth]{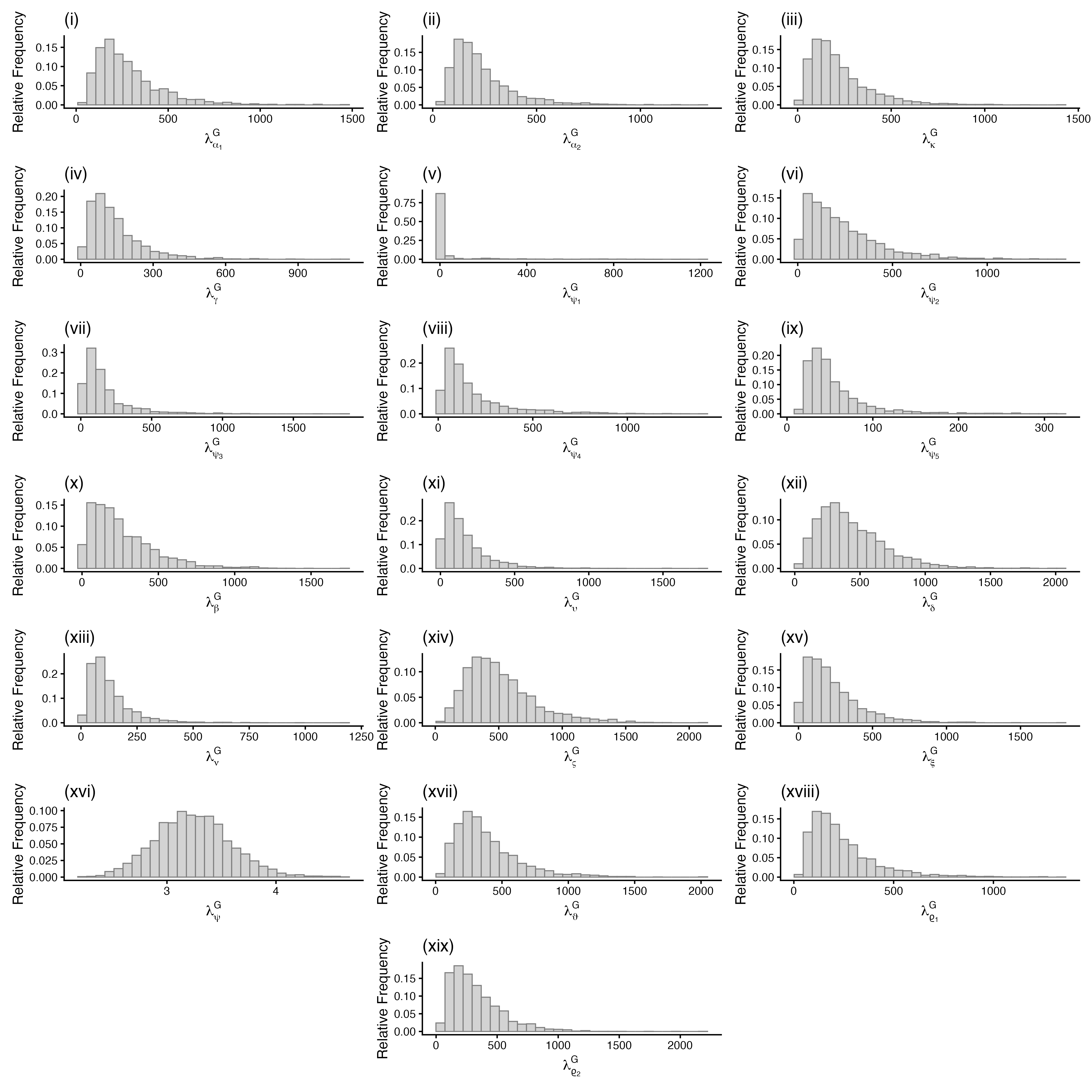}
    \caption{Histogram of the precision parameters from model $G$ in the main manuscript.}
\end{figure}

$ $
\begin{table}[h]
\centering
\caption{Empirical conversion rates of the top eight EPL teams between seasons $2014$-$15$ and $2024$-$25$. The top 8 are selected as per Section 5.1 of the main manuscript.}
\label{tab:atk}
\scalebox{0.8}{
\begin{tabular}{@{}ccccccccc@{}}
\toprule
 &
  MCI &
  TOT &
  LEI &
  CHE &
  AVL &
  LEE &
  ARS &
  MUN \\ \midrule
Shots taken per match &
  $14.06$ &
  $11.52$ &
  $9.31$ &
  $12.17$ &
  $9.46$ &
  $9.83$ &
  $11.56$ &
  $11.24$ \vspace{.2cm}\\
Goals scored per match&
  $1.66$ &
  $1.22$ &
  $0.96$ &
  $1.19$ &
  $0.90$ &
  $0.89$ &
  $1.25$ &
  $1.07$ \vspace{.2cm}\\
Conversion rate &
  $11.79$ &
  $10.59$ &
  $10.34$ &
  $9.79$ &
  $9.56$ &
  $9.01$ &
  $10.78$ &
  $9.51$  \\ \bottomrule
\end{tabular}
}
\end{table}

\begin{table}
\centering
\caption{Empirical conceding rates of the top eight EPL teams between seasons $2014$-$15$ and $2023$-$24$. The top 8 are selected as per Section 5.1 of the main manuscript.}
\label{tab:def}
\scalebox{0.8}{
\begin{tabular}{@{}ccccccccc@{}}
\toprule
 &
  BRN &
  MUN &
  TOT &
  WOL &
  SWA &
  SUN &
  ARS &
  BHA \\ \midrule
Shots conceded per match &
  $12.50$ &
  $9.21$ &
  $9.35$ &
  $9.91$ &
  $10.99$ &
  $13.27$ &
  $8.58$ &
  $9.71$ \vspace{.2cm}\\
Goals conceded per match &
  $0.94$ &
  $0.71$ &
  $0.76$&
  $0.88$ &
  $0.90$ &
  $0.99$ &
  $0.67$ &
  $0.87$ \vspace{.2cm}\\
Conceding rate &
  $7.55$ &
  $7.71$ &
  $8.16$ &
  $8.88$ &
  $8.20$ &
  $7.47$ &
  $7.89$ &
  $8.94$ \\ \bottomrule
\end{tabular}
}
\end{table}

\begin{table}
\centering
\caption{Empirical scoring percentages (in descending order) tabulated against other factors. Numbers in the bracket signify scoring percentages.}
\label{tab:prob}
\scalebox{0.8}{
\begin{tabular}{@{}ccccccccc@{}}
\toprule
Variables &
  \multicolumn{7}{c}{Factors} \\ \midrule
Seasons &
  \begin{tabular}[c]{@{}c@{}}$2024$-$25$\\ ($9.99$)\end{tabular} &
  \begin{tabular}[c]{@{}c@{}}$2023$-$24$\\ ($9.88$)\end{tabular} &
  \begin{tabular}[c]{@{}c@{}}$2019$-$20$\\ ($9.74$)\end{tabular} &
  \begin{tabular}[c]{@{}c@{}}$2022$-$23$\\ ($9.60$)\end{tabular} &
  \begin{tabular}[c]{@{}c@{}}$2018$-$19$\\ ($9.35$)\end{tabular} &
  \begin{tabular}[c]{@{}c@{}}$2017$-$18$\\ ($9.21$)\end{tabular} &
  \begin{tabular}[c]{@{}c@{}}$2021$-$22$\\ ($9.17$)\end{tabular} \vspace{.1cm}\\
  Seasons &
  \begin{tabular}[c]{@{}c@{}}$2020$-$21$\\ ($9.10$)\end{tabular} &
  \begin{tabular}[c]{@{}c@{}}$2016$-$17$\\ ($8.97$)\end{tabular} &
  \begin{tabular}[c]{@{}c@{}}$2015$-$16$\\ ($8.49$)\end{tabular} &
  \begin{tabular}[c]{@{}c@{}}$2014$-$15$\\ ($7.68$)\end{tabular} &
  &
  \vspace{.7cm}\\
\begin{tabular}[c]{@{}c@{}}Away team\\ formations\end{tabular} &
  \begin{tabular}[c]{@{}c@{}}$3$-$5$-$2$\\ ($9.87$)\end{tabular} &
  \begin{tabular}[c]{@{}c@{}}$3$-$4$-$2$-$1$\\ ($9.81$)\end{tabular} &
  \begin{tabular}[c]{@{}c@{}}$4$-$3$-$3$\\ ($9.51$)\end{tabular} &
  \begin{tabular}[c]{@{}c@{}}$4$-$4$-$2$\\ ($9.44$)\end{tabular} &
  \begin{tabular}[c]{@{}c@{}}$4$-$2$-$3$-$1$\\ ($9.03$)\end{tabular} &
  \begin{tabular}[c]{@{}c@{}}other\\ ($8.68$)\end{tabular} &
  \begin{tabular}[c]{@{}c@{}}$4$-$1$-$4$-$1$\\ ($8.59$)\end{tabular}
   \vspace{.7cm}\\

   \begin{tabular}[c]{@{}c@{}}Game\\ advantage\end{tabular}&
  \begin{tabular}[c]{@{}c@{}} 2\\ ($13.34$)\end{tabular} &
  \begin{tabular}[c]{@{}c@{}}2+\\ ($12.24$)\end{tabular} &
  \begin{tabular}[c]{@{}c@{}}1\\ ($11.02$)\end{tabular} &
   \begin{tabular}[c]{@{}c@{}} 0\\ ($8.65$)\end{tabular} &
  \begin{tabular}[c]{@{}c@{}}-1\\ ($7.71$)\end{tabular} &
  \begin{tabular}[c]{@{}c@{}}-2\\ ($7.36$)\end{tabular} &
  \begin{tabular}[c]{@{}c@{}}-2-\\ ($7.03$)\end{tabular}
  \vspace{.7cm}\\
  
  \begin{tabular}[c]{@{}c@{}}Player\\ position\end{tabular}&
  \begin{tabular}[c]{@{}c@{}} FWR\\ ($12.34$)\end{tabular} &
  \begin{tabular}[c]{@{}c@{}}AM\\ ($9.43$)\end{tabular} &
  \begin{tabular}[c]{@{}c@{}}MID\\ ($7.13$)\end{tabular} &
   \begin{tabular}[c]{@{}c@{}} DM\\ ($5.92$)\end{tabular} &
  \begin{tabular}[c]{@{}c@{}}DEF\\ ($5.91$)\end{tabular} & &
  \vspace{.7cm}\\
 
\begin{tabular}[c]{@{}c@{}}Scoring\\ time\end{tabular}&
  \begin{tabular}[c]{@{}c@{}}$61$-$75$\\ ($9.57$)\end{tabular} &
  \begin{tabular}[c]{@{}c@{}}$75$+\\ ($9.54$)\end{tabular} &
  \begin{tabular}[c]{@{}c@{}}$46$-$60$\\ ($9.18$)\end{tabular} &
  \begin{tabular}[c]{@{}c@{}}$16$-$30$\\ ($9.06$)\end{tabular} &
  \begin{tabular}[c]{@{}c@{}}$0$-$15$\\ ($9.05$)\end{tabular} &
  \begin{tabular}[c]{@{}c@{}}$31$-$45$\\ ($8.63$)\end{tabular} &
   \vspace{.7cm}\\
\begin{tabular}[c]{@{}c@{}}Home/away\\ match\end{tabular}&
  \begin{tabular}[c]{@{}c@{}}Home\\ ($9.22$)\end{tabular} &
  \begin{tabular}[c]{@{}c@{}}Away\\ ($9.17$)\end{tabular} &
   &
   &
   &
   &
   \vspace{.7cm}\\
Shot type &
  \begin{tabular}[c]{@{}c@{}}Right\\ ($9.23$)\end{tabular} &
  \begin{tabular}[c]{@{}c@{}}Left\\ ($9.14$)\end{tabular} &
   &
   &
   &
   &
   \vspace{.7cm}\\
Situation &
  \begin{tabular}[c]{@{}c@{}}Open-play\\ ($9.72$)\end{tabular} &
  \begin{tabular}[c]{@{}c@{}}Set-piece\\ ($6.88$)\end{tabular} &
   &
   &
   &
   &
   \\ \bottomrule
\end{tabular}
}
\end{table}
\end{document}